\documentclass[twocolumn]{aastex701}

\graphicspath{{./}}

\usepackage{amsmath}
\usepackage{bm}
\newcommand{\nbasecat}{2086}
\newcommand{\nsample}{289}
\newcommand{\nundersc}{114}
\newcommand{\noutlier}{11}
\begin{document}

\title{Extragalactic Probes for a Galactic Model: Validating the NE2025 Galactic Electron Density Model using CHIME Fast Radio Bursts}
\correspondingauthor{Daniel Amouyal}
\email{daniel.amouyal@mail.mcgill.ca}
\author[0009-0005-5370-7653]{Daniel Amouyal}
\email{daniel.amouyal@mail.mcgill.ca}
\affiliation{Trottier Space Institute, McGill University, 3550 rue University, Montr\'eal, QC H3A 2A7, Canada}
\affiliation{Department of Physics, McGill University, 3600 rue University, Montr\'eal, QC H3A 2T8, Canada}

\author[0009-0004-7990-4930]{Chlo\'e Legu\'e}
\email{chloe.legue@mail.mcgill.ca}
\affiliation{Trottier Space Institute, McGill University, 3550 rue University, Montr\'eal, QC H3A 2A7, Canada}
\affiliation{Department of Physics, McGill University, 3600 rue University, Montr\'eal, QC H3A 2T8, Canada}

\author[0000-0002-4209-7408]{Calvin Leung}
\email{calvin_leung@berkeley.edu}
\affiliation{Miller Institute for Basic Research, Stanley Hall, Room 206B, Berkeley, CA 94720, USA}
\affiliation{Department of Astronomy, University of California, Berkeley, CA 94720, USA}

\author[0000-0002-6823-2073]{Kaitlyn Shin}
\email{kaitshin@caltech.edu}
\affiliation{Cahill Center for Astronomy and Astrophysics, MC 249-17, California Institute of Technology, Pasadena, CA 91125, USA}

\author[0009-0009-9343-4193]{Wenke Xia}
\email{wenke.xia@mail.mcgill.ca}
\affiliation{Trottier Space Institute, McGill University, 3550 rue University, Montr\'eal, QC H3A 2A7, Canada}
\affiliation{Department of Physics, McGill University, 3600 rue University, Montr\'eal, QC H3A 2T8, Canada}

\author[0000-0001-9345-0307]{Victoria M.~Kaspi}
\email{victoria.kaspi@mcgill.ca}
\affiliation{Trottier Space Institute, McGill University, 3550 rue University, Montr\'eal, QC H3A 2A7, Canada}
\affiliation{Department of Physics, McGill University, 3600 rue University, Montr\'eal, QC H3A 2T8, Canada}

\author[0000-0002-3980-815X]{Shion Andrew}
\email{shiona@mit.edu}
\affiliation{MIT Kavli Institute for Astrophysics and Space Research, Massachusetts Institute of Technology, 77 Massachusetts Ave, Cambridge, MA 02139, USA}
\affiliation{Department of Physics, Massachusetts Institute of Technology, 77 Massachusetts Ave, Cambridge, MA 02139, USA}

\author[0000-0002-8376-1563]{Alice P.~Curtin}
\email{alice.curtin@mcgill.ca}
\affiliation{Trottier Space Institute, McGill University, 3550 rue University, Montr\'eal, QC H3A 2A7, Canada}
\affiliation{Department of Physics, McGill University, 3600 rue University, Montr\'eal, QC H3A 2T8, Canada}
\affiliation{Anton Pannekoek Institute for Astronomy, University of Amsterdam, Science Park 904, 1098 XH Amsterdam, The Netherlands}

\author[0000-0003-4098-5222]{Fengqiu Adam Dong}
\email{fadong@yorku.ca}
\affiliation{Department of Physics and Astronomy, York University, 4700 Keele Street, Toronto, ON M3J 1P3, Canada}

\author[0009-0006-1258-4228]{Maxwell Fine}
\email{maxwell.fine@mail.mcgill.ca}
\affiliation{Trottier Space Institute, McGill University, 3550 rue University, Montr\'eal, QC H3A 2A7, Canada}
\affiliation{Department of Physics, McGill University, 3600 rue University, Montr\'eal, QC H3A 2T8, Canada}

\author[0000-0001-8384-5049]{Emmanuel Fonseca}
\email{emmanuel.fonseca@mail.wvu.edu}
\affiliation{Department of Physics and Astronomy, West Virginia University, P.O. Box 6315, Morgantown, WV 26506, USA}
\affiliation{Center for Gravitational Waves and Cosmology, West Virginia University, Chestnut Ridge Research Building, Morgantown, WV 26505, USA}

\author[0000-0002-3382-9558]{B.~M.~Gaensler}
\email{gaensler@ucsc.edu}
\affiliation{Department of Astronomy and Astrophysics, University of California, Santa Cruz, 1156 High Street, Santa Cruz, CA 95060, USA}
\affiliation{Dunlap Institute for Astronomy \& Astrophysics, University of Toronto, 50 St.~George Street, Toronto, ON M5S 3H4, Canada}
\affiliation{David A.~Dunlap Department of Astronomy \& Astrophysics, University of Toronto, 50 St.~George Street, Toronto, ON M5S 3H4, Canada}

\author[0000-0003-2317-1446]{Jason W.~T.~Hessels}
\email{jason.hessels@mcgill.ca}
\affiliation{Trottier Space Institute, McGill University, 3550 rue University, Montr\'eal, QC H3A 2A7, Canada}
\affiliation{Department of Physics, McGill University, 3600 rue University, Montr\'eal, QC H3A 2T8, Canada}
\affiliation{Anton Pannekoek Institute for Astronomy, University of Amsterdam, Science Park 904, 1098 XH Amsterdam, The Netherlands}
\affiliation{ASTRON, Netherlands Institute for Radio Astronomy, Oude Hoogeveensedijk 4, 7991 PD Dwingeloo, The Netherlands}

\author[0009-0001-2196-8251]{Affan Khadir}
\email{affan.khadir@mail.mcgill.ca}
\affiliation{Trottier Space Institute, McGill University, 3550 rue University, Montr\'eal, QC H3A 2A7, Canada}
\affiliation{Department of Physics, McGill University, 3600 rue University, Montr\'eal, QC H3A 2T8, Canada}

\author[0009-0004-4176-0062]{Afrokk Khan}
\email{afrasiyab.khan@mcgill.ca}
\affiliation{Trottier Space Institute, McGill University, 3550 rue University, Montr\'eal, QC H3A 2A7, Canada}
\affiliation{Department of Physics, McGill University, 3600 rue University, Montr\'eal, QC H3A 2T8, Canada}

\author[0000-0002-7164-9507]{Robert Main}
\email{robert.main@mcgill.ca}
\affiliation{Dominion Radio Astrophysical Observatory, Herzberg Astronomy \& Astrophysics Research Centre, National Research Council Canada, 717 White Lake Rd., Kaleden, BC, V0H 1K0 Canada}

\author[0000-0002-0786-7307]{Kyle McGregor}
\email{kyle.mcgregor@mail.mcgill.ca}
\affiliation{Trottier Space Institute, McGill University, 3550 rue University, Montr\'eal, QC H3A 2A7, Canada}
\affiliation{Department of Physics, McGill University, 3600 rue University, Montr\'eal, QC H3A 2T8, Canada}

\author[0000-0002-2551-7554]{Daniele Michilli}
\email{danielemichilli@gmail.com}
\affiliation{Laboratoire d'Astrophysique de Marseille, Aix-Marseille Univ., CNRS, CNES, Marseille, France}

\author[0000-0001-7491-046X]{Nicole Mulyk}
\email{nicole.mulyk@mail.mcgill.ca}
\affiliation{Trottier Space Institute, McGill University, 3550 rue University, Montr\'eal, QC H3A 2A7, Canada}
\affiliation{Department of Physics, McGill University, 3600 rue University, Montr\'eal, QC H3A 2T8, Canada}

\author[0000-0002-0940-6563]{Mason Ng}
\email{mason.ng@mcgill.ca}
\affiliation{Trottier Space Institute, McGill University, 3550 rue University, Montr\'eal, QC H3A 2A7, Canada}
\affiliation{Department of Physics, McGill University, 3600 rue University, Montr\'eal, QC H3A 2T8, Canada}

\author[0000-0003-0510-0740]{Kenzie Nimmo}
\altaffiliation{NASA Hubble Fellow.}
\email{knimmo@northwestern.edu}
\affiliation{Center for Interdisciplinary Exploration and Research in Astronomy, Northwestern University, 1800 Sherman Avenue, Evanston, IL 60201, USA}

\author[0000-0002-8897-1973]{Ayush Pandhi}
\email{ayush.pandhi@mcgill.ca}
\affiliation{Trottier Space Institute, McGill University, 3550 rue University, Montr\'eal, QC H3A 2A7, Canada}
\affiliation{Department of Physics, McGill University, 3600 rue University, Montr\'eal, QC H3A 2T8, Canada}

\author[0009-0008-7264-1778]{Swarali Shivraj Patil}
\email{sp00049@mix.wvu.edu}
\affiliation{Department of Physics and Astronomy, West Virginia University, P.O. Box 6315, Morgantown, WV 26506, USA}
\affiliation{Center for Gravitational Waves and Cosmology, West Virginia University, Chestnut Ridge Research Building, Morgantown, WV 26505, USA}

\author[0000-0002-8912-0732]{Aaron B.~Pearlman}
\altaffiliation{NASA Hubble Fellow.}
\email{aaron.b.pearlman@mit.edu}
\affiliation{Trottier Space Institute, McGill University, 3550 rue University, Montr\'eal, QC H3A 2A7, Canada}
\affiliation{Department of Physics, McGill University, 3600 rue University, Montr\'eal, QC H3A 2T8, Canada}
\affiliation{MIT Kavli Institute for Astrophysics and Space Research, Massachusetts Institute of Technology, 77 Massachusetts Ave, Cambridge, MA 02139, USA}

\author[0009-0008-2000-6959]{Sachin Pradeep E.~T.}
\email{sachin.pradeepetakkepravanthulicheri@mail.mcgill.ca}
\affiliation{Trottier Space Institute, McGill University, 3550 rue University, Montr\'eal, QC H3A 2A7, Canada}
\affiliation{Department of Physics, McGill University, 3600 rue University, Montr\'eal, QC H3A 2T8, Canada}

\author[0000-0002-4623-5329]{Mawson W.~Sammons}
\email{mawson.sammons@lam.fr}
\affiliation{Laboratoire d'Astrophysique de Marseille, Aix-Marseille Univ., CNRS, CNES, Marseille, France}

\author[0000-0003-3154-3676]{Ketan R.~Sand}
\email{ketan.sand@mail.mcgill.ca}
\affiliation{Trottier Space Institute, McGill University, 3550 rue University, Montr\'eal, QC H3A 2A7, Canada}
\affiliation{Department of Physics, McGill University, 3600 rue University, Montr\'eal, QC H3A 2T8, Canada}

\author[0000-0002-7374-7119]{Paul Scholz}
\email{pscholz@yorku.ca}
\affiliation{Department of Physics and Astronomy, York University, 4700 Keele Street, Toronto, ON M3J 1P3, Canada}

\author[0000-0002-2088-3125]{Kendrick Smith}
\email{kmsmith@perimeterinstitute.ca}
\affiliation{Perimeter Institute of Theoretical Physics, 31 Caroline Street North, Waterloo, ON N2L 2Y5, Canada}

\author[0000-0001-9784-8670]{Ingrid Stairs}
\email{stairs@astro.ubc.ca}
\affiliation{Department of Physics and Astronomy, University of British Columbia, 6224 Agricultural Road, Vancouver, BC V6T 1Z1, Canada}

\begin{abstract}
    Free electrons in the Milky Way impart dispersion and scattering on radio waves traversing the Galaxy. NE2025 is the most recently published Galactic electron density model; here, we compare the model's prediction against measured properties of fast radio bursts (FRBs) from the second CHIME/FRB baseband catalog. First, we test the model's scattering predictions, using \nsample\ arcminute-level localized FRBs. Scattering timescales are measured from coherently de-dispersed, microsecond-resolution baseband data along low ($|b|\leq15^\circ$) Galactic latitude sightlines. Our measured FRB scattering values are generally consistent with NE2025 predictions, the majority ($55.7\%$) at least as scattered as estimated by the model. We identify a statistically significant cluster ($>4.1\sigma$) of bursts with scattering below maximum NE2025 predictions traversing a region ($\ell\in[144.5^\circ,179^\circ]$, $|b|\leq7.5^\circ$) of the Perseus arm of the Milky Way. In addition, we discuss FRB\,20200124C, the only catalog source whose dispersion measure (DM) falls below the NE2025 Galactic disk maximum DM prediction; its localization places it behind the S117 Cygnus region clump, and PSR\,J2108+4516, a pulsar on an adjacent sightline, confirms that NE2025 overestimates the electron column density in that region. We suggest model revisions to both the Perseus arm's turbulence and the S117 geometry, demonstrating the direct use of FRBs in constraining Galactic electron density models. We also present a lookup table providing maximum Galactic DM predictions from major Galactic electron density models, for integration into FRB detection pipelines.
\end{abstract}

\section{Introduction}
\label{sec:intro}
Free electrons in the Milky Way are an important component of the Galactic interstellar medium (ISM). They contribute to the dispersion measure (DM) of radio transients and the temporal broadening of their signal due to scattering. Mapping the distribution of free electrons in the ISM has been a sustained observational effort since the discovery of pulsars nearly 60 years ago \citep{Hewish1968}. Early models incorporated azimuthally symmetric disks \citep{Manchester1981}, later augmented by plasma scattering observables \citep{Cordes1991}, followed by the four-arm spiral structure of \citet{Taylor1993}, with subsequent model generations informed by a growing archive of pulsar distance, dispersion, and scattering measurements, as well as active galactic nuclei (AGN) scattering measurements.

The Galactic electron density model NE2001 \citep{Cordes2002,Cordes2003} has been  widely cited for over two decades. Its calibration sample was larger than those of its predecessors, incorporating both pulsar and AGN scattering measurements, and it introduced explicit clumps and voids for anomalous sightlines, with a dedicated component for the ISM in the local vicinity. NE2001 established a forward-propagation framework for the scattering timescale ($\tau$): for given coordinates and distance or DM, the model first computes the corresponding scattering measure (SM) before converting to a scattering timescale via a physical model (see \citet{Cordes2002} for the formalism). \citet{Bhat2004} showed that NE2001 underestimates scattering for approximately 75\% of inner-Galaxy pulsars, motivating the arm-density and clump revisions in subsequent models. The Galactic electron density model by \citet{Yao2017}, YMW16, adopted the spiral arm catalog of \citet{Hou2014} and achieved roughly 50\% better DM-distance accuracy over NE2001 on its 189-pulsar calibration set. To compute scattering timescales, YMW16 uses the empirical relation of \citet{Krishnakumar2015}, a direct DM to scattering ($\tau$--DM) mapping. This relation varies with direction, and because it is derived from Galactic pulsars, applying it to sightlines or geometries they do not represent, such as high-DM paths toward the Galactic anticenter or extragalactic sources, can substantially misestimate scattering (see \citealt{Ocker2021}). 

NE2025 \citep{Ocker2026} is a Galactic electron density model developed as a substantial revision of NE2001, fitting the same component architecture against 171 pulsars with parallax and globular cluster distances. The fit optimizes three criteria simultaneously: residuals in DM-implied distance; residuals in log scattering timescale; and $N_{>\mathrm{mod}}$, the count of pulsars whose observed DM exceeds the model maximum along their sightline, drawing from the $\approx4200$ pulsars in the Australia Telescope National Facility (ATNF) Pulsar Catalogue \citep{Manchester2005}. NE2025's resulting median DM-distance accuracy on the model's validation set is $20\times$ better than NE2001.

\begin{figure}
    \centering
    \includegraphics[width=\columnwidth]{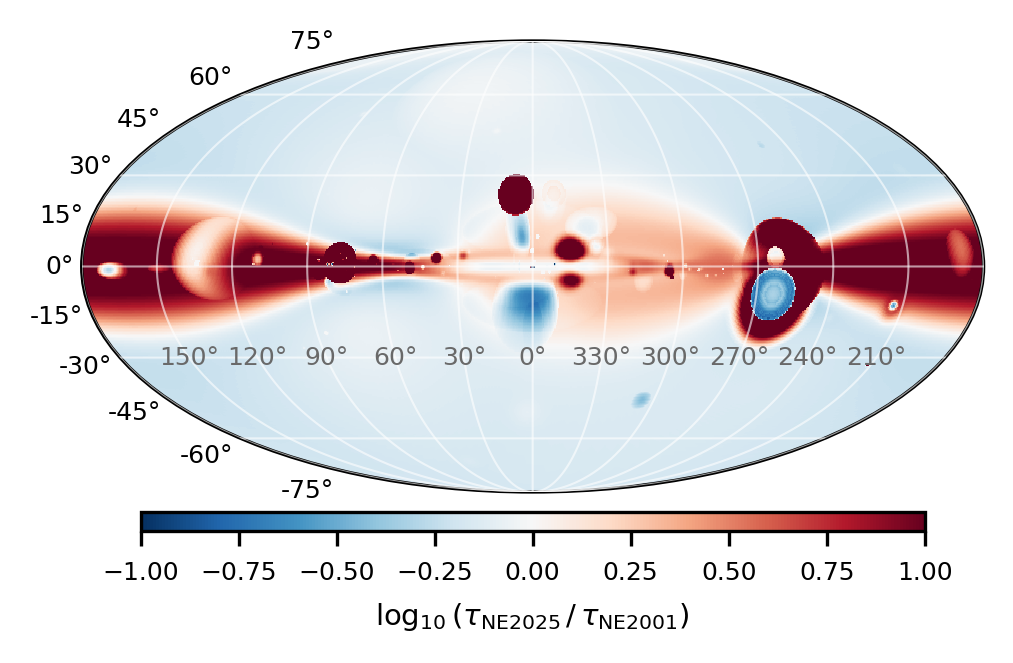}
    \caption{
    All-sky map in Galactic coordinates of $\log_{10}(\tau_\mathrm{NE2025}/\tau_\mathrm{NE2001})$, the log-ratio of the maximum pulse-broadening time at 1\,GHz for each model, integrated through the entire Galaxy, for ${\sim}2.6\times10^5$ uniformly distributed sightlines at 0.5\degr\ resolution. Red (blue) indicates sightlines where NE2025 \citep{Ocker2026} predicts greater (lesser) scattering than NE2001 \citep{Cordes2002, Cordes2003}. White grid marks show intervals of 30\degr\ in Galactic longitude and latitude.}
    \label{fig:ratiomap}
\end{figure}

NE2025 preserves the same mechanism for obtaining scattering timescales as its predecessor \citep{Cordes2002}. When tested on 568 pulsar scattering measurements, the deviation from NE2025's scattering predictions essentially matches that of the empirical $\tau$--DM relation \citep{Krishnakumar2015, Cordes2022}. The ratio between the Galactic scattering predicted for an extragalactic source in NE2025 and NE2001, shown in Figure~\ref{fig:ratiomap}, highlights the regions of increased turbulence modeled in the Galactic plane. Unlike NE2001, NE2025 is not explicitly calibrated against new AGN scattering measurements. While scattering measurements of extragalactic sources (for example, see \citealt{Patil2026}) inform certain model components \citep{Ocker2026}, the parallax-localized pulsars are predominantly within 3\,kpc. Extragalactic sources that traverse the entire ISM in a given direction can be used to validate NE2025 predictions of the entire Milky Way contribution to DM and scattering, independently of the model's calibration sample.

Fast radio bursts (FRBs) are micro- to millisecond-duration flashes of coherent radio emission of extragalactic origin \citep{Lorimer2007, Thornton2013, Petroff2022}. Each FRB sightline traverses the full column of ionized gas between source and Earth, tracing the burst's host galaxy, the intergalactic medium, the Milky Way's halo, and the Galactic ISM. FRBs originate isotropically across the sky \citep{Josephy2021}, probing lines of sight independently of the pulsar population used to calibrate NE2025. FRBs are subject to the same ISM propagation effects as pulsars. Being extragalactic, their DM and scattering timescales carry contributions from their host galaxy ISM and halo, the  intergalactic medium (IGM), the  circumgalactic media (CGM) potentially intersected by the sightline, as well as the Milky Way halo and disk ISM. Thus, FRBs provide upper limits on the maximum Galactic DM and scattering timescale along a given sightline \citep{Cook2023, Patil2026}.

The Canadian Hydrogen Intensity Mapping Experiment (CHIME) \citep{Amiri2022} is a transit radio telescope near Penticton, British Columbia. Its FRB detection backend \citep{Amiri2018} has made CHIME/FRB the leading detector of unique FRB sources, reflected in the thousands of FRBs with total intensity data in the second CHIME/FRB catalog \citep{Abbott2026catalog}. For a subset of its detections, the amplitude and phase of radio waves detected by CHIME antennas are also divided into frequency channels and stored as \emph{baseband} data \citep{Michilli2021}. Baseband data can be used to coherently correct for the effect of dispersion, which removes any intra-channel smearing of the signal due to residual dispersion. Baseband data are recorded at a time resolution of $2.56\,\mu$s, compared with $\sim$$0.983\,$ms for the real-time detection data. As phase information is preserved, the baseband data can be recombined offline into new beams on the sky, localizing each FRB to arcminute precision. The Second CHIME/FRB Baseband Catalog \citep{CHIME2026basecat2} presents \nbasecat\ CHIME/FRB baseband detections, providing the dataset for the population-level comparison of measured scattering timescales and the NE2025 predictions that we undertake here.

In this paper, we use \nsample\ FRBs from the Second CHIME/FRB Baseband Catalog \citep{CHIME2026basecat2} with Galactic coordinates where the scattering contribution from the Milky Way as predicted by NE2025 is measurable.  For each FRB we obtain scattering timescale measurements, and we conduct the first population-level test of NE2025 scattering predictions, focusing on the underscattered part of the distribution. Additionally, we present an FRB from \citet{Abbott2026catalog} whose improved localization places its DM below the NE2025 maximum, potentially rendering its extragalactic classification ambiguous. We then propose revisions to NE2025's parameters addressing the discrepancies raised, and we discuss the implications for extragalactic use of NE2025 and for the role of FRBs in calibrating future models.

The paper is organized as follows: 
Section~\ref{sec:data} describes the selection criteria for our sample, baseband data collection and processing and the framework for extracting scattering timescales. Section~\ref{sec:underscatter} provides our analysis of FRBs underscattered with respect to NE2025 predictions; Section~\ref{sec:FRB20200124C} discusses a specific case of a Catalog 2 CHIME/FRB source with DM below maximal NE2025 predictions; Section~\ref{sec:analysis} presents two localized refits of NE2025 to address the results of the preceding sections, with our findings discussed in Section~\ref{sec:discussion}. Section~\ref{sec:conclusions} summarizes our conclusions.

\section{Data Processing and Sample Selection}\label{sec:data}

We describe below the instrument, processing pipeline, and our sample selection criteria for the FRBs with DM and scattering timescale measurements we compare against NE2025.

\subsection{CHIME/FRB}\label{sec:chimefrb}

\begin{figure*}[htbp!]
    \centering
    \includegraphics[width=0.49\textwidth, trim=52 124 360 444, clip]{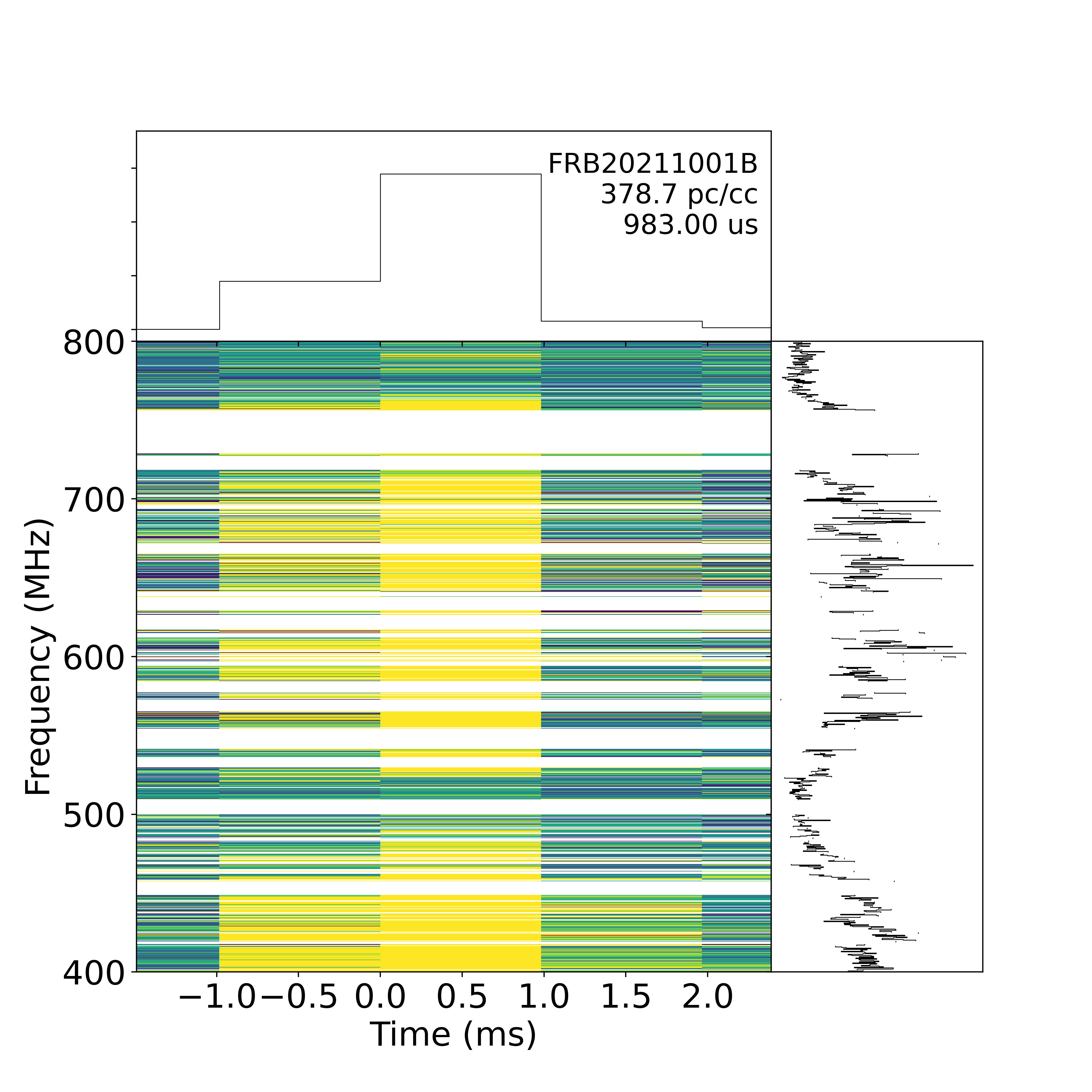}
    \hfill
    \includegraphics[width=0.49\textwidth, trim=52 124 360 444, clip]{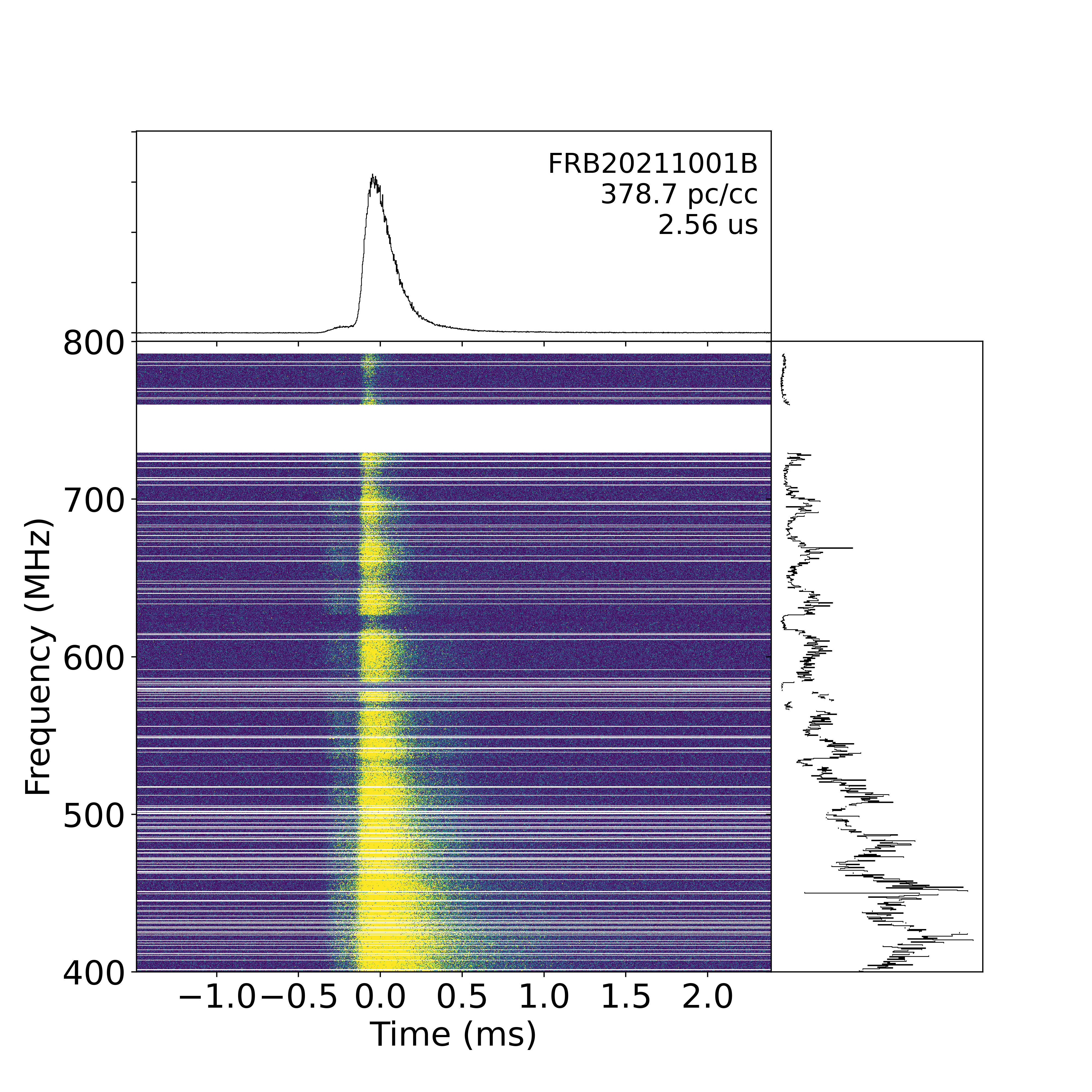}
    \caption{Dynamic spectra for FRB\,20211001B, from incoherently de-dispersed, real-time detection data (left) and baseband data (right). The burst is de-dispersed at $378.7\,\mathrm{pc\,cm}^{-3}$ DM, and the improved temporal resolution ($983.0\,\mu$s to $2.56\,\mu$s) allows for a clear visualization of the burst's scattering tail \citep{CHIME2026basecat2}. The burst's scattering timescale of $\tau=0.0098$\,ms at 1\,GHz was only detectable in baseband data, with the no-scattering model reported in \citet{Abbott2026catalog}. The spectra are different as baseband data is re-beamformed to the source localization, thus significantly reducing beam response. Masked frequency channels (white; $42\%$ of channels in the left panel and $22\%$ in the right) reflect RFI excision, and differ between panels as the two data products use different frequency channelization. Intensity variations with frequency in unmasked channels are consistent with scintillation and the $\sim$$30$\,MHz instrumental ripple of CHIME \citep{Amiri2022}.}
    \label{fig:intensity_baseband}
\end{figure*}

CHIME is a transit interferometer at the Dominion Radio Astrophysical Observatory comprising four 20\,m $\times$ 100\,m cylindrical reflectors, each instrumented with 256 dual-polarization feeds spanning 400--800\,MHz \citep{Amiri2018}. Real-time Fast Fourier Transform (FFT) beamforming \citep{Ng2017,Masui2019FFT} synthesizes 1024 formed beams searched by the CHIME/FRB backend's de-dispersion and Radio Frequency Interference (RFI) excision pipeline at 16,384 frequency channels and $\sim$0.983\,ms cadence \begin{NoHyper}\citep{Amiri2018}\end{NoHyper}. Events exceeding a real-time signal-to-noise threshold of 12 trigger the recording of baseband data from all 1024 antennas \citep{CHIME2026basecat2}, the raw input to the baseband analysis pipeline.

\subsection{Baseband Pipeline}\label{sec:baseband_pipeline}

Triggered baseband recordings have a time resolution of 2.56\,$\mu$s across 390.625\,kHz channels with complete Stokes information for each event \citep{Amiri2018, Michilli2021}. In offline processing the data undergoes  coherent de-dispersion and the source position is refined via a grid of formed beams fit against an empirical beam-response model. The resulting localizations reach subarcminute precision, and the coherently de-dispersed baseband data provide the microsecond time resolution required to resolve burst morphology and scattering on the timescales measured in this paper. An example of the improvement in scattering timescale detection using baseband data over real-time detection data is presented in Figure~\ref{fig:intensity_baseband}. The CHIME/FRB Collaboration's Second Baseband Catalog \citep{CHIME2026basecat2} presents these data for \nbasecat\ events.
 
\subsection{Morphology Pipeline}\label{sec:fitburst}

We measure burst morphology from dynamic spectra formed from coherently de-dispersed baseband data using \texttt{fitburst} \citep{Fonseca2024fitburst}, a weighted least-squares framework that models each dynamic spectrum as a sum of sub-burst components, each with an amplitude, intrinsic width, arrival time, and running power-law spectral shape; for some bursts, an independent amplitude is instead fit in each frequency channel to accommodate structure such as that caused by scintillation. A common DM and scattering timescale is shared by all components of a burst; we do not test for differences in scattering between components within the same burst. Following the baseband morphology pipeline introduced by \citet{Sand2023} and applied at scale by \citet{Sand2025} and \citet{Curtin2025}, we generate initial component counts and parameter guesses before the joint optimization: the de-dispersed time profile is iteratively downsampled until it reaches a minimum signal-to-noise ratio (S/N) of 10 or a maximum downsampling factor of 256 (whichever condition is met first), smoothed, and searched for peaks, and the resulting candidate sub-bursts are fit with a preliminary sum of exponentially modified Gaussians to seed the full \texttt{fitburst} model. 

We adopt the structure-maximizing DM reported by the Second CHIME/FRB Baseband Catalog \citep{CHIME2026basecat2} where available, and otherwise the S/N-maximizing DM. Following \citet{Sand2023} and \citet{Sand2025}, we fix the dispersion frequency-scaling index to $\epsilon = 2$, and the scattering frequency-scaling index at $\alpha = 4$. This value is expected when scattering is dominated by a single scale of density fluctuations \citep{Rickett1977}, such as the inner scale of a Kolmogorov spectrum in strong scattering; otherwise a Kolmogorov spectrum gives $\alpha = 4.4$ (see \citealt{Bhat2004}). The scattering timescale $\tau$ is left as the free global parameter once the per-component shape parameters are computed. Some bursts in our sample may exhibit unresolved marching-down sub-structure or closely blended sub-bursts \citep{Sand2025} which our fitting procedure is unable to distinguish from scattering; in these cases, the true propagation-based scattering timescale would be lower than reported. 

For each burst, we fit both a no-scattering model ($\tau=0$ held fixed) and a scattering \texttt{fitburst} model (where $\tau$ is a degree of freedom), preferring the model validated by an F-test for the significance of the additional free parameter \citep{Fonseca2024fitburst}. When a no-scattering fit is preferred, the burst's temporal width (the Gaussian fit's $\sigma$) at the lowest observed frequency is taken as an upper limit on the scattering timescale, assuming the detected width reflects temporal broadening due to scattering alone. For no-scattering bursts with multiple fitted sub-burst components the minimum width component across the burst is adopted as the scattering upper limit, under the assumption that all components would undergo the same scattering, and any additional width would be due to intrinsic burst morphology. Choosing instead the maximum width component does not impact the classification of the FRBs as described in Section~\ref{sec:pop_stats}, or the results of this work.

We set the \texttt{fitburst} reference frequency for the scattering computation to $\nu_r = 400$\,MHz, as in \
\citet{Abbott2026catalog}. Every scattering timescale is scaled from this 400\,MHz value to a common reporting frequency of 1\,GHz using $\tau \propto \nu^{-\alpha}$ with $\alpha = 4.0$. All values of $\tau_\mathrm{obs}$ in this paper follow this scaling.

The fitted $\tau_\mathrm{obs}$ depends on the assumptions of the fit, which can contribute to the scatter and offsets in Figure~\ref{fig:tau_comparison}. Departures from a running power-law spectrum are expected to have little effect on $\tau_\mathrm{obs}$: in \texttt{fitburst}, the spectrum mainly sets how the amplitude varies with frequency, whereas $\tau$ is constrained by the pulse shape in time \citep{Fonseca2024fitburst}. The exponential broadening function assumes a single thin screen. Thick media or multiple screens lengthen the rise time, which the fit can absorb into the intrinsic width \citep{Sand2025}, and the fitted $\tau$ depends on the assumed broadening function \citep{Bhat2004}. A medium with power-law density fluctuations can also yield a non-exponential broadening function \citep{Cordes2022}. Fitting an exponential can then bias $\tau_\mathrm{obs}$ high \citep{Geiger2025}, while errors in the modeled emitted pulse can bias it in either direction. For a power-law medium, the mean scattering time can exceed the $1/e$ time that our fits approximately measure \citep{Cordes2022}. NE2025, however, is fit to pulsar broadening times that are roughly $1/e$ times or are converted from scintillation bandwidths \citep{Cordes2002,Ocker2026}, so a constant difference between the two definitions is largely absorbed into the model's fluctuation parameters. Differences that vary between sightlines remain.

\begin{figure*}
    \centering
    \includegraphics[width=\textwidth]{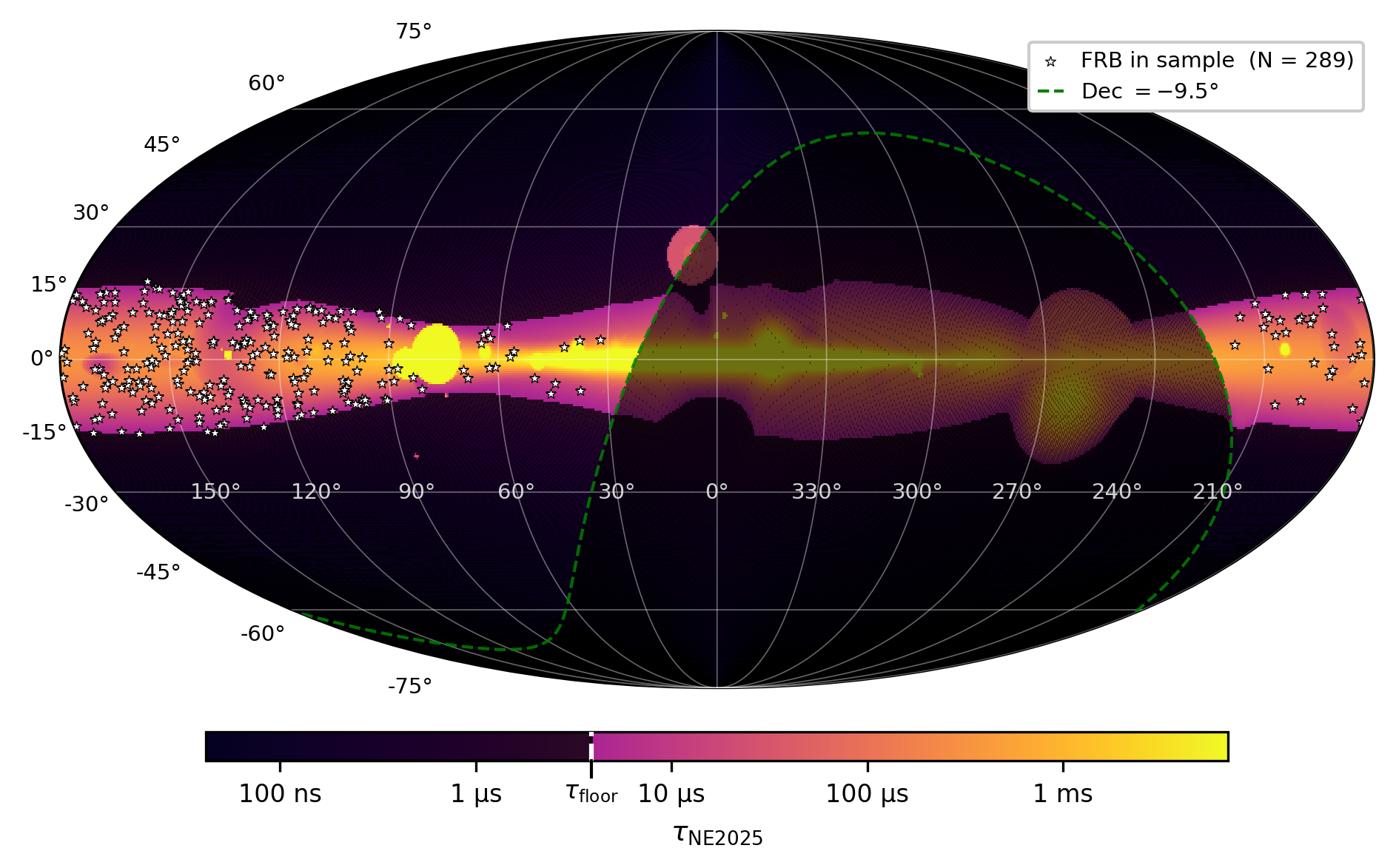}
    \caption{Map, in Galactic coordinates, of the maximum Milky Way disk contribution to scattering timescale as predicted by NE2025 ($\tau_\mathrm{NE2025}$), highlighting the region satisfying our selection criterion $\tau_\mathrm{NE2025} > \tau_\mathrm{floor}$, as described in Section~\ref{sec:selection}. The dimmed region below the green dashed line (where the declination Dec$=-9.5^\circ$) is beyond the CHIME/FRB field of view \citep{Abbott2026catalog}. The \nsample\ FRBs that constitute our sample are shown as white stars.}
    \label{fig:resolvability_map}
\end{figure*}

\subsection{Sample Selection}\label{sec:selection}

Applying \texttt{fitburst} to every FRB with baseband data in the catalog is challenging given the per-event computational and manual cost (Section~\ref{sec:fitburst}). We therefore restrict our analysis to the subset of sightlines for which a scattering measurement below the NE2025 prediction is achievable in principle.

We set our selection threshold using the shortest scattering timescale measured on baseband data by \citet{Sand2025}, 30\,$\mu$s at 600\,MHz, or $\tau_\mathrm{floor} \approx 3.89\,\mu$s at 1\,GHz. This constraint is not a hard limit of the scattering measurable using \texttt{fitburst} of baseband data.

For each baseband localization, we query the NE2025 forward-modeled scattering prediction for the ISM contribution to a plane-wave extragalactic source along that sightline, yielding $\tau_\mathrm{NE2025}$, the maximum Galactic scattering contribution predicted at 1\,GHz. A sightline is retained for \texttt{fitburst} analysis only if $
\tau_\mathrm{NE2025} > \tau_\mathrm{floor}$. The \nsample\ FRBs from the Second CHIME/FRB Baseband catalog \citep{CHIME2026basecat2} on sightlines satisfying this condition constitute our sample. 

Figure~\ref{fig:resolvability_map} shows the distribution of the sample FRBs and highlights the Galactic region satisfying this criterion, with the CHIME/FRB field of view overlaid. This region is confined to within $\pm 15\deg $ of the Galactic plane, where the majority of ISM structure is concentrated.

\section{A Population-Level Test of NE2025}\label{sec:underscatter}

Of the \nsample\ sample sightlines described in Section~\ref{sec:selection}, \nundersc\ have a measured $\tau_\mathrm{obs}$ (or, for events with no detected scattering, a width-derived upper limit) below the NE2025 prediction at greater than $1\sigma$ measurement significance, providing the first population-level test of NE2025's scattering predictions. The underscattered FRBs are detailed in Table~\ref{tab:underscattered} of Appendix~\ref{app:table}, and their population distribution is analyzed below (Section~\ref{sec:pop_stats}). One of these, FRB\,20200124C, additionally presents an extragalactic DM inconsistent with NE2025's maximum Galactic disk prediction along its sightline, to be discussed in Section~\ref{sec:FRB20200124C}.

The sample includes 161 FRBs with a measured $\tau_\mathrm{obs} \geq \tau_\mathrm{NE2025}$, as expected for an extragalactic source. Their median $\log_{10}(\tau_\mathrm{obs}/\tau_\mathrm{NE2025})$ is $0.686$, with a spread ($\sigma=0.65$) consistent with NE2025's and below the spread (0.76 rms) of the empirical $\tau$--DM relation for pulsars \citep{Krishnakumar2015, Cordes2022}. Thirteen of the 161 (8.1\%) exceed $2\sigma$ and two (1.2\%) exceed $3\sigma$. The median value reflects extragalactic scattering accumulated on top of the Galactic component, consistent with turbulence contributions from beyond the Galactic disk.

There are 14 sightlines with temporal width upper limits that exceed $\tau_\mathrm{NE2025}$. As only an upper limit is available, they can be confirmed as neither above nor below the prediction of NE2025, and are excluded from both the underscattered FRB classification and the aforementioned count of FRBs with $\tau_\mathrm{obs} \geq \tau_\mathrm{NE2025}$.

\subsection{FRBs with Scattering Below NE2025 Prediction}\label{sec:pop_stats}

We compare the DM distribution of the FRBs where  $\tau_\mathrm{obs} < \tau_\mathrm{NE2025}$ ($N=\nundersc$) against the full sample ($N=\nsample$) and against the full Baseband Catalog population ($N=1748$ unique sources) \citep{CHIME2026basecat2} via Kolmogorov--Smirnov tests; neither rejects the null of a common parent distribution (p-values of 0.995 and 0.189, respectively). The underscattered subset of FRBs is therefore not distinguished by its DM selection.

As a further check on our sample selection, we tested whether the underscattered classification (\mbox{$\tau_\mathrm{obs} < \tau_\mathrm{NE2025}$}) is sensitive to each source's reported baseband positional uncertainty rather than only the central coordinate. For each of the \nundersc\ underscattered sightlines, we drew 1000 Monte Carlo (MC) samples of (RA, Dec) from independent Gaussians using $3\times$ the Catalog's reported per-axis $1\sigma$ localization uncertainty \citep{CHIME2026basecat2, Michilli2021}, re-evaluated the NE2025 extragalactic plane-wave prediction at each sampled position, and checked whether the classification held throughout the sampled region. Across all \nundersc\ sightlines, the median scattering timescale estimated by NE2025 for the MC draws was at most $2.5\%$ lower than $\tau_\mathrm{NE2025}$ obtained from the central coordinate, and the underscattered classification was not affected.

\begin{figure}
    \centering
    \includegraphics[width=\columnwidth]{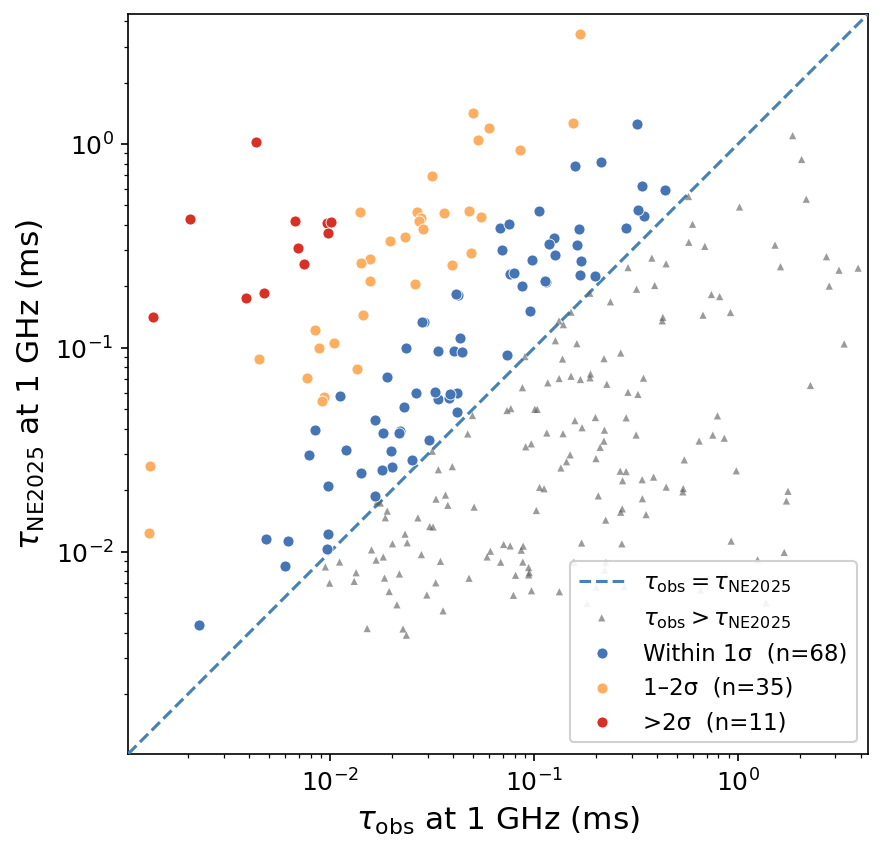}
    \caption{Observed vs.\ NE2025-predicted scattering timescale ($\tau_\mathrm{obs}$ vs.\ $\tau_\mathrm{NE2025}$, both referenced at 1\,GHz). Points show the \nundersc\ underscattered sightlines ($\tau_\mathrm{obs} < \tau_\mathrm{NE2025}$), colored by their deviation from the NE2025 prediction in units of $\sigma$ (blue: within $1\sigma$, $n=68$; orange: $1$--$2\sigma$, $n=35$; red: beyond $2\sigma$, $n=11$), where $\sigma=0.76$, as discussed in Section~\ref{sec:pop_stats}. Gray triangles show the remaining sample sightlines where $\tau_\mathrm{obs} \geq \tau_\mathrm{NE2025}$. FRB\,20200124C, discussed in Section~\ref{sec:FRB20200124C}, is beyond the range of this plot, with $\tau_\mathrm{obs} = 2.03$\,ms against a predicted $\tau_\mathrm{NE2025} = 59.9$\,ms, both at 1\,GHz. }
    \label{fig:tau_comparison}
\end{figure}

Figure~\ref{fig:tau_comparison} compares $\tau_\mathrm{obs}$ against $\tau_\mathrm{NE2025}$ for the \nsample\ sightlines, highlighting the \nundersc\ underscattered FRBs. We use the scatter of the observed $\tau$--DM relationship for Galactic pulsars \citep{Cordes2022}, setting $\sigma=0.76$ for $\log_{10}(\tau_\mathrm{obs}/\tau_\mathrm{NE2025})$. Of these \nundersc\ FRBs, 68 (59.6\%) are within $1\sigma$ of the NE2025 estimation, 35 (30.7\%) are between $1$ and $2\sigma$, and \noutlier\ (9.6\%) exceed $2\sigma$. 

We verify whether the distribution of FRBs with scattering below the predictions of NE2025, specifically the count beyond $2\sigma$, is consistent with a Gaussian distribution. As a null hypothesis, we take NE2025 to describe the FRB sightlines as well as it does those of Galactic pulsars. Following \citet{Cordes2003}, we assume a Gaussian scatter in $\log_{10}\tau$, with a spread comparable to that of NE2025's pulsar residuals \citep{Ocker2026}. As \nundersc\ underscattered FRBs are selected upon satisfying $\tau_\mathrm{obs} < \tau_\mathrm{NE2025}$, the appropriate null distribution for the tail fraction is not the full  Gaussian but its positive half. Under $X=\log_{10}(\tau_\mathrm{NE2025}/\tau_\mathrm{obs}) \sim \mathcal{N}(0.03, 0.76^2)$, using NE2025's stated median and the empirical rms scatter values, truncated to $X>0$, the conditional probability of exceeding the $2\sigma$ threshold ($1.52$) is
\begin{equation}\label{eq:tail_null}
p_\mathrm{tail} = P(X > 1.52 \mid X > 0) = 4.84\%,
\end{equation}
corresponding to an expected count of $5.5$ events from \nundersc , compared to the \noutlier\ observed. A binomial test (\noutlier\ events out of \nundersc\ trials, null probability $p=0.0484$) gives $p = 0.023$, equivalent to a one-sided significance of $2.0 \sigma$. Scaling from 400\,MHz to 1\,GHz with $\alpha=4.4$ instead of 4.0 (Section~\ref{sec:fitburst}) would lower each $\log_{10}(\tau_\mathrm{obs}/\tau_\mathrm{NE2025})$ used here by 0.16. Our choice therefore does not overstate the number of underscattered sightlines or the size of their offsets. Although this aggregate excess is modest, there is a spatial concentration of the underscattered FRBs and the beyond $2\sigma$ outliers in a single region, analyzed in the following section.

\begin{figure*}
    \centering
    \includegraphics[width=\textwidth]{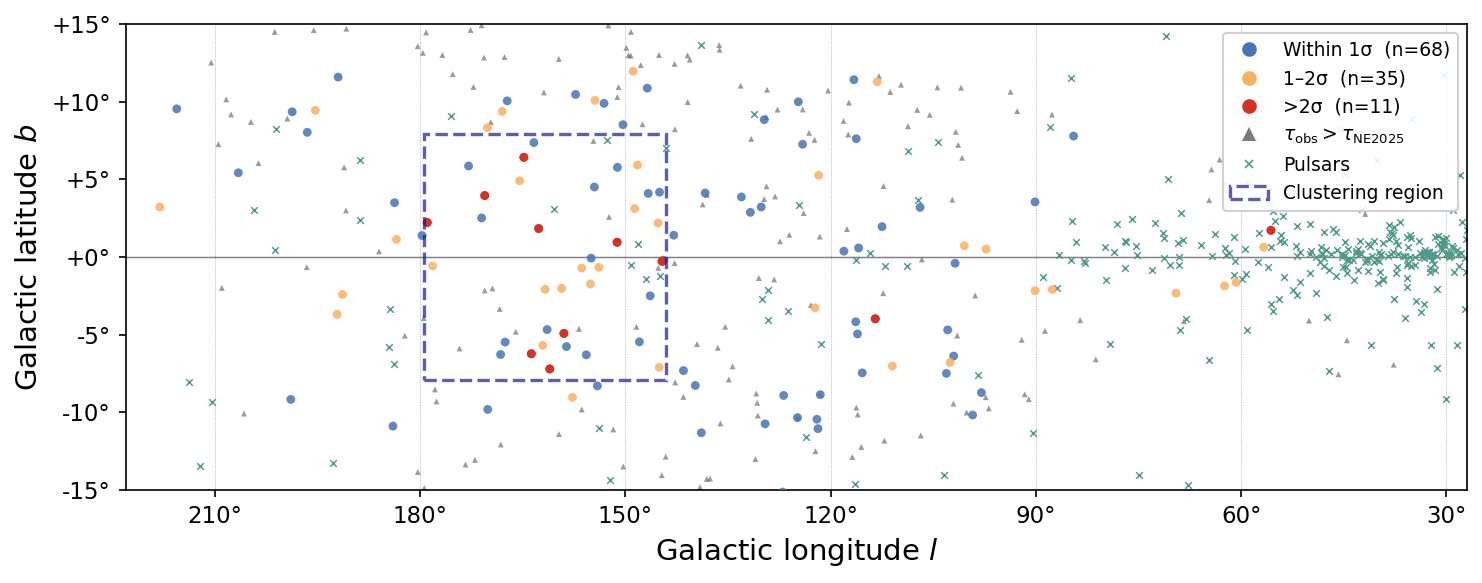}
    \caption{Galactic-coordinate sky distribution of the \nundersc\ sightlines with scattering timescale below the NE2025 prediction, colored by deviation from the NE2025 prediction as in Figure~\ref{fig:tau_comparison}. Pulsars with scattering measurements in the NE2025 calibration data \citep{Ocker2026} are shown as teal crosses. The dashed box marks the region identified by the scan statistic of Section~\ref{sec:perseus_corridor} ($\ell\in[144.5^\circ,179^\circ]$, $|b|\leq7.5^\circ$), within which are nine of the eleven $>2\sigma$ outliers.}
    \label{fig:outlier_skymap}
\end{figure*}

\subsection{A Region of Overestimated Scattering in NE2025}\label{sec:perseus_corridor}

To establish whether there is a spatial clustering of underscattered FRBs, and thereby identify specific model components in NE2025 where scattering is overestimated, we use a scan statistic (described below). Figure~\ref{fig:outlier_skymap} shows the sky distribution of the \nundersc\ FRBs with $\tau_\mathrm{obs} < \tau_\mathrm{NE2025}$, colored by deviation from model expectation as in Figure~\ref{fig:tau_comparison}. The identified clustering region is marked with the blue dashed rectangle.

A scan statistic searches a defined space for its most significantly clustered region, correcting for the number of candidate regions considered \citep{Kulldorff1997}. Here, the space is a grid of Galactic longitude and latitude windows. Galactic latitude is kept symmetric ($|b|\leq b_\mathrm{max}$), like NE2025's spiral arm density function \citep{Ocker2026}. At each window, a one-sided Fisher's exact test \citep{Fisher1935} compares the underscattered event rate inside it to the rate outside. For a window containing $n$ of the $N$ sightlines, with $x$ of its sightlines underscattered out of $K$ underscattered sightlines overall, the null probability is given by the hypergeometric distribution,

\begin{equation}
P(X=x)=\frac{\binom{K}{x}\binom{N-K}{n-x}}{\binom{N}{n}},
\end{equation}and the one-sided Fisher probability is the probability of obtaining $x$ or more underscattered sightlines in the window by chance. We record the most significant window found.  

To calibrate this result, we repeat the same search across $10^5$ trials, each time with the event labels (above or below expected scattering) randomly shuffled among the real FRB positions, removing any true spatial pattern. The corrected significance is the fraction of trials that produce a window at least as significant as the one found in the real data. A related use of spatial scan statistics was presented by \citet{delaFuenteMarcos2008}, who searched for overdensities of Galactic open clusters.

Applying the scan to the \nsample\ sample sightlines identifies the region most significantly enriched in underscattered events: $\ell\in[144.5^\circ,179^\circ]$, $|b|\leq7.5^\circ$ (Figure~\ref{fig:outlier_skymap}), containing $46$ sightlines ($15.9\%$ of the sample) and $36$ of the $114$ underscattered events ($31.6\%$). The odds of a sightline being underscattered are $7.6\times$ higher inside this region than outside it, with a corrected significance of $p=2\times10^{-5}$ ($>4.1\sigma$, one-sided). Nine of the eleven $>2\sigma$ outliers fall within this region. Under the Gaussian null of Section~\ref{sec:pop_stats}, $\sim 1.7$ outliers would be expected among the region's $36$ underscattered sightlines.

The nine outliers within the region span $\ell=144.6^\circ$--$178.9^\circ$ and lie on both sides of the plane. A single compact structure is unlikely to affect all of them, suggesting that NE2025 overestimates scattering on the scale of the spiral arm. Of the five NE2025 calibration pulsars in the region with scattering measurements (J0332+5434, J0343+5312, J0357+5236, J0358+5413, and J0502+4654; \citealt{Ocker2026}; Figure~\ref{fig:outlier_skymap}), four are scattered less than the model predicts at their distances, with $\log_{10}(\tau_\mathrm{obs}/\tau_\mathrm{NE2025})$ between $-1.24$ and $-0.15$, although none beyond $2\sigma$.

In Section~\ref{sec:analysis_perseus}, we examine the NE2025 Perseus arm parameters that raise the predicted scattering in the clustering region (Figure~\ref{fig:ratiomap}) and attempt a revision.

\section{FRB\,20200124C: A DM Edge Case}\label{sec:FRB20200124C}

\begin{figure}
    \centering
    \includegraphics[width=\columnwidth]{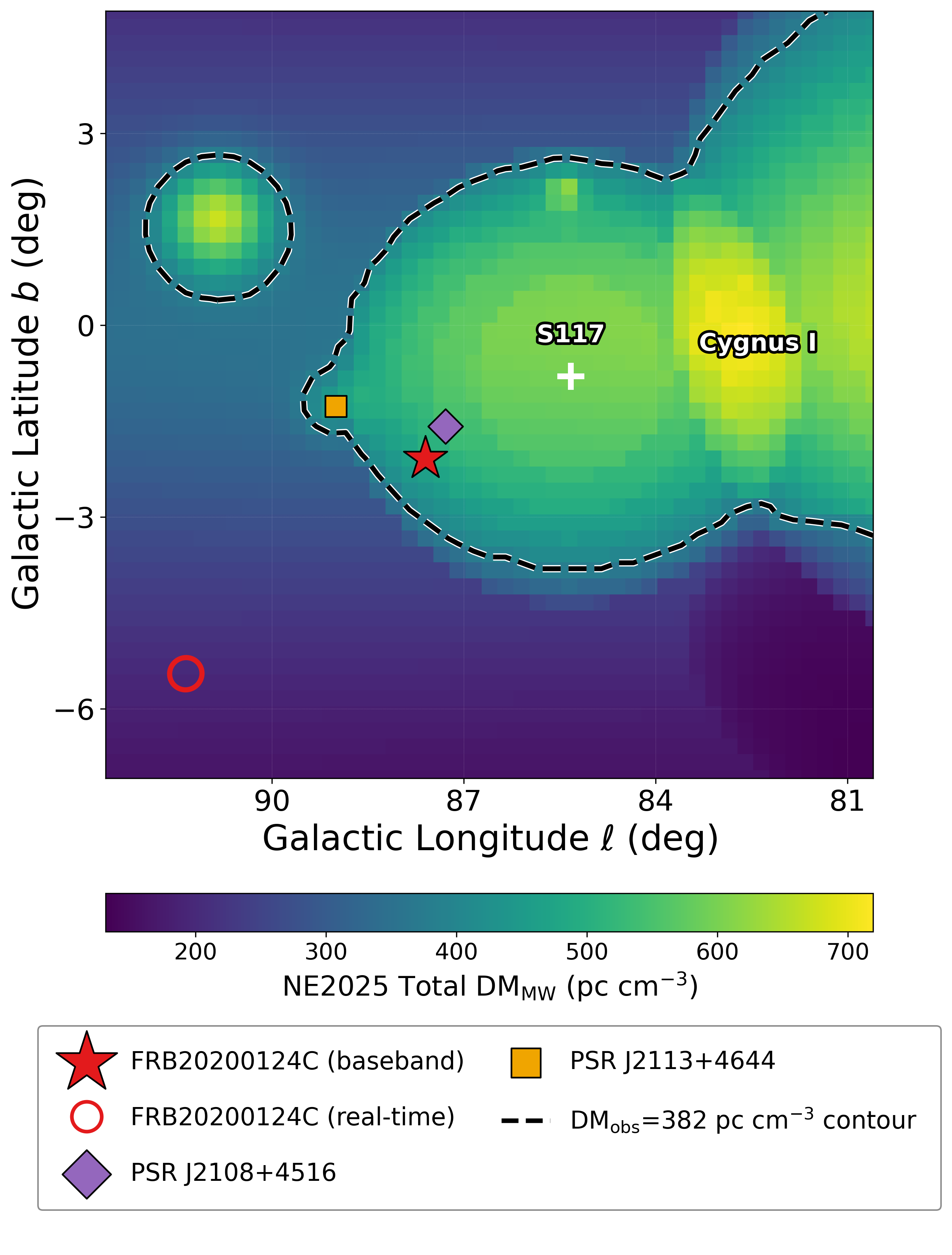}
    \caption{Maximum Galactic DM (NE2025) for the S117 clump region in the Cygnus complex. Indicated is FRB\,20200124C (red star), as well as its real-time localization, shown as a red circle describing its 68\% confidence region per \citet{Abbott2026catalog}, which placed it outside the S117 clump. The FRB's observed DM of $381.7$\,pc\,cm$^{-3}$ is indicated as a contour with a dashed line. The nearest NE2025 parallax calibrator PSR\,J2113+4644 (orange square) is marked, along with PSR\,J2108+4516 (purple diamond), which also has an (optical) parallax.}
    \label{fig:cygnus}
\end{figure}

FRB\,20200124C %
lies in the direction of the Cygnus complex, substantially revised in NE2025 \citep{Ocker2026}. An initial real-time localization \citep{Abbott2026catalog} ($\ell=91.35^\circ$, $b=-5.45^\circ$) placed the burst where NE2025 predicts a maximum Galactic DM of only $198.6$\,pc\,cm$^{-3}$, comfortably below the observed $\mathrm{DM}_\mathrm{obs}=381.7$\,pc\,cm$^{-3}$, consistent with an extragalactic origin. The refined baseband localization \citep{CHIME2026basecat2} ($\ell=87.60^\circ$, $b=-2.09^\circ$), offset $5.03^\circ$ from the real-time position, instead places the burst behind the S117 H\,\textsc{ii} clump \citep{Ocker2026}, as shown in Figure~\ref{fig:cygnus}. S117 is centered at $\ell=85.3^\circ$, $b=-0.8^\circ$ at a distance $D_c=1.5$\,kpc, with radius $r_c=0.094$\,kpc, electron density $n_e=1.3$\,cm$^{-3}$, and fluctuation parameter $F_c=10.0$. At the refined localization, NE2025 predicts a maximum of $483.6$\,pc\,cm$^{-3}$, exceeding $\mathrm{DM}_\mathrm{obs}$ by $101.9$\,pc\,cm$^{-3}$, the only Catalog\,2 event for which this extragalactic/Galactic reclassification occurs. NE2001 and YMW16 predict $316.1$\,pc\,cm$^{-3}$ and $330.1$\,pc\,cm$^{-3}$, respectively, at the same baseband position, both below $\mathrm{DM}_\mathrm{obs}$: the model DM excess is specific to NE2025's Cygnus revision. Under NE2025, $\mathrm{DM}_\mathrm{obs}$ would place the source $5.4$\,kpc away from us, within the Galaxy.

An observed DM deficit alone cannot distinguish a genuinely Galactic source from an extragalactic one behind an overestimating model. A single-pulse search (\textsc{TransientX}, see \citealp{transientx}) on CHIME/Pulsar data and a periodicity search (\textsc{PRESTO} \texttt{accelsearch}, see \citealp{presto}) on six CHIME/Pulsar observations (MJD $61164$--$61171$) \citep{Amiri2021b} both yielded no detection, disfavoring a Galactic pulsar origin unless highly intermittent (but see \citealt{CHIMERetraction}). A Probabilistic Association of Transients to their Hosts (PATH) \citep{Aggarwal2021} host galaxy search returned no definitive association or candidates, as expected for a crowded low-latitude field with only an $\sim$arcminute localization. 

We searched for Galactic pulsars with parallax distances near the sightline. The nearest NE2025 calibration pulsar, J2113+4644 ($1.6^\circ$ away from FRB\,20200124C), does not intersect S117, and is assigned its own, separate clump. PSR\,J2108+4516 \citep{Andersen2023}, $0.53^\circ$ from the sightline and absent from NE2025's calibration sample, does fall behind S117. Its distance, $3.26(14)$\,kpc, comes from a Gaia EDR3 parallax of its OB companion \citep{gaia1,gaia3}. Because the pulsar's DM varies with orbital phase, its minimum observed value, $81.7$\,pc\,cm$^{-3}$ \citep{Andersen2023}, is an upper limit on the line-of-sight ISM column; NE2025 predicts $249$\,pc\,cm$^{-3}$ at that distance, an over-prediction of $167$\,pc\,cm$^{-3}$ tracking the same S117 contribution between $1.4$--$1.6$\,kpc for FRB\,20200124C. The pulsar's scattering is circumstellar-dominated and varies from negligible to $33$\,ms at 1\,GHz. A low-scattering epoch with $\tau=0.27$\,ms \citep{Andersen2023} limits the interstellar contribution to well below NE2025's $36.7$\,ms prediction. This NE2025 over-prediction places the pulsar beyond the $2\sigma$ threshold defined in Section~\ref{sec:pop_stats}.

The large over-prediction of the pulsar's DM and scattering by NE2025 suggests that the DM of FRB\,20200124C, also behind the S117 structure, is over-predicted as well. We attempt a revision by refitting S117 to account for these sources, as detailed in Section~\ref{sec:analysis_s117}.

\section{Refitting NE2025 Components}\label{sec:analysis}

Sections~\ref{sec:underscatter} and \ref{sec:FRB20200124C} identify two regions in NE2025 where the predictions of DM and/or scattering can be improved: a localized scattering excess in a region of the Perseus arm, and a DM and scattering excess through the clump S117, corroborated by both FRB\,20200124C and PSR\,J2108+4516. We attempt regional revisions, incorporating the FRBs themselves as fit constraints alongside pulsars: the goal is for the FRBs' observed DMs to remain above the model's maximum Galactic prediction, and their scattering timescales to be at least as consistent with a Gaussian distribution about the model estimation, with the same tolerance as for pulsars (Section~\ref{sec:pop_stats}). These regional refits adhere to the same three optimization criteria as NE2025 itself (Section~\ref{sec:intro}). We fit via $\chi^2$ minimization, following \citet{Ocker2026}'s own criteria (their Appendix~B), as detailed in the following sections. We note one simplification: unlike pulsars, whose scattering arises entirely within the Galaxy, treating FRB scattering as symmetrically distributed about the model prediction is not strictly correct for an extragalactic source. Host, intervening, and IGM contributions can only add to the Galactic term, so the expectation is that $\tau_\mathrm{obs}$ is equal to, or larger than, a correctly calibrated $\tau_\mathrm{NE2025}$. We do not implement this one-sided treatment here, leaving it for future work.

\subsection{Scattering in the Perseus Arm}\label{sec:analysis_perseus}

Before attempting a revision of the model, we explore what parameters in NE2025 contribute to the scattering predictions for the clustering region (Section~\ref{sec:perseus_corridor}). NE2025 \citep{Ocker2026} raises the electron density parameter ($n_e$) for the Perseus arm by a factor of $3.7$ over NE2001 to correct DM under-predictions for pulsars beyond NE2001's maximum, while reducing the arm electron density fluctuation parameter for all spiral arms, $F_a$, from $5.0$ to $3.7$. Because $\mathrm{SM}\propto F\times n_e^2$ \citep{Cordes2002, Ocker2026}, the net change in the predicted scattering timescale is $(3.7/5.0)\times 3.7^2 \approx 10\times$, an amplification by an order of magnitude.

While patching individual FRB sightlines with dedicated voids (where the electron density or fluctuation parameter is locally smaller) is possible, we instead attempt a revision of the Perseus arm's own parameters. We first modify only the arm's electron density (\texttt{narm4} in NE2025's model code, \texttt{mwprop}), reducing it from the published value of $3.7$ to $1.9$ within the clustering region, while holding the global fluctuation parameter $F_a=3.7$ fixed. This resolves the region's scattering excess, reducing the outlier count to below the expected Gaussian value. However, applying the same density reduction across the Perseus arm's full sky crossing ($\ell\approx50$--$250^\circ$), rather than only the outlier region, causes 46 pulsars to have observed DMs exceeding the maximum NE2025 prediction, violating the model's own DM-based fitting criterion \citep{Ocker2026}.

We therefore vary only the Perseus arm's scattering. NE2025 applies a single fluctuation parameter, $F_a=3.7$, to all spiral arms \citep{Ocker2026}. We add a Perseus weight, \texttt{farm4}, that multiplies $F_a$ for that arm alone; \texttt{mwprop} includes this per-arm term but does not apply it to the scattering calculation. Following \citet{Ocker2026}'s own scattering-fit criterion (a population-averaged $\chi^2$ in $\log_{10}(\tau_\mathrm{obs}/\tau_\mathrm{model})$, their Eq.~B4), we fit \texttt{farm4} across the FRBs and pulsars crossing the Perseus arm, at the published, DM-safe \texttt{narm4}$=3.7$. \texttt{farm4} converges to $0.75$ ($68\%$ confidence interval: $0.66$--$0.85$), corresponding to an effective arm fluctuation $F_a\times\texttt{farm4}\approx 2.8$, down from NE2025's published $3.7$. The revised value shifts the mean $\log_{10}(\tau_\mathrm{obs}/\tau_\mathrm{NE2025})$ scattering residual modestly for FRBs and pulsars, from $-0.11$ and $+0.06$ at the published value to $+0.03$ and $+0.10$, respectively. Both changes remain well within NE2025's own $0.65$ sightline-to-sightline scatter. Of the \noutlier\ outliers, $7$ shift to within $2\sigma$ under the revised parameter, leaving a total of $4$ FRBs underscattered beyond $2\sigma$, consistent with the $\sim5$ expected by chance alone (Section~\ref{sec:pop_stats}).

\subsection{The S117 Clump}\label{sec:analysis_s117}

The published S117 clump (Section~\ref{sec:FRB20200124C}) was added to account for the DM and scattering of parallax-free pulsars from the Five-hundred-meter Aperture Spherical radio Telescope (FAST) Galactic Plane Pulsar Snapshot (GPPS) survey \citep{Han_2021} residing along its line of sight \citep{Han_2025, Jing2025}. FRB\,20200124C and PSR\,J2108+4516 provide two further, independent constraints on the DM contribution of S117.

Following the aim of \citet{Ocker2026}'s criterion for constructing this clump (their Eq.~B5, minimizing $N_{>\mathrm{mod}}$, the number of pulsars whose observed DM exceeds the model's maximum along their sightline), we fit S117's center position (distance and Galactic coordinates), radius, electron density, and fluctuation parameter. We minimize a single penalized least-squares objective,
\begin{equation}\label{eq:s117_objective}
\begin{aligned}
\mathcal{S} = {} & \sum_i\left(\frac{\Delta\mathrm{DM}_i}{\sigma_\mathrm{DM}}\right)^2
+ \sum_j\frac{\log_{10}^2(\tau_{\mathrm{mod},j}/\tau_{\mathrm{obs},j})}{\sigma_\tau^2+\sigma_j^2} \\
& + \left[\frac{\log_{10}(D_\mathrm{J2041}/D_\mathrm{J2041,0})}{0.4}\right]^2
+ \sum_k\left(\frac{p_k-p_{k,0}}{s_k}\right)^2 .
\end{aligned}
\end{equation}
The first sum is over DM constraints. For PSR\,J2108+4516, $\Delta\mathrm{DM}$ is the difference between the predicted DM at its parallax distance of $3.26$\,kpc and its average observed DM. For the remaining constraints it is the amount by which a limit is violated, and zero otherwise: FRB\,20200124C's predicted maximum cannot exceed its observed DM, and the predicted maximum toward each FAST-GPPS and ATNF pulsar (without a parallax distance) cannot fall below its observed DM. We adopt $\sigma_\mathrm{DM}=17.38$\,pc\,cm$^{-3}$, the scatter between observed and NE2025-predicted DM among 33 NE2025 calibration pulsars with parallax distances in $\ell\in[50^\circ,250^\circ]$, $|b|\leq10^\circ$.

The second sum is over the scattering of six FAST-GPPS pulsars (following Eq.~B4 of \citealt{Ocker2026}), at distances assigned from their DMs by the published model. Here $\tau_\mathrm{mod}$ is the NE2025 prediction with the trial clump parameters, $\tau_\mathrm{obs}$ is the measured scattering time at 1\,GHz, $\sigma_\tau=0.76$ (Section~\ref{sec:pop_stats}), and $\sigma_j$ is the measurement uncertainty in $\log_{10}\tau_\mathrm{obs}$. One of the six, PSR\,J2041+4551, has no DM limit, as the model reaches its observed DM even without S117. Its distance, $D_\mathrm{J2041}$, is instead inferred from its DM for each trial clump, and the third term holds it near $D_\mathrm{J2041,0}=5.44$\,kpc, the value inferred with the published clump, with an adopted uncertainty of $0.4$ in $\log_{10}D_\mathrm{J2041}$. The last sum is a weak prior toward the published clump: $p_k$ are $n_e$, $r_c$, $F_c$, and the position offsets in $\ell$ and $b$; $p_{k,0}$ are their published values (zero for the offsets); and $s_k$ is $0.6\,p_{k,0}$ for the first three and $1^\circ$ for the offsets. The scattering of PSR\,J2108+4516 and FRB\,20200124C are consistency checks, not constraints.

We minimize $\mathcal{S}$ with the derivative-free Nelder--Mead algorithm \citep{Nelder1965} as implemented in \texttt{SciPy} \citep{Virtanen2020}. We prefer this to a dense grid search because the clump's hard boundary produces discontinuous changes in the predicted DM and scattering as its position and radius vary.

\begin{figure}
    \centering
    \includegraphics[width=\columnwidth]{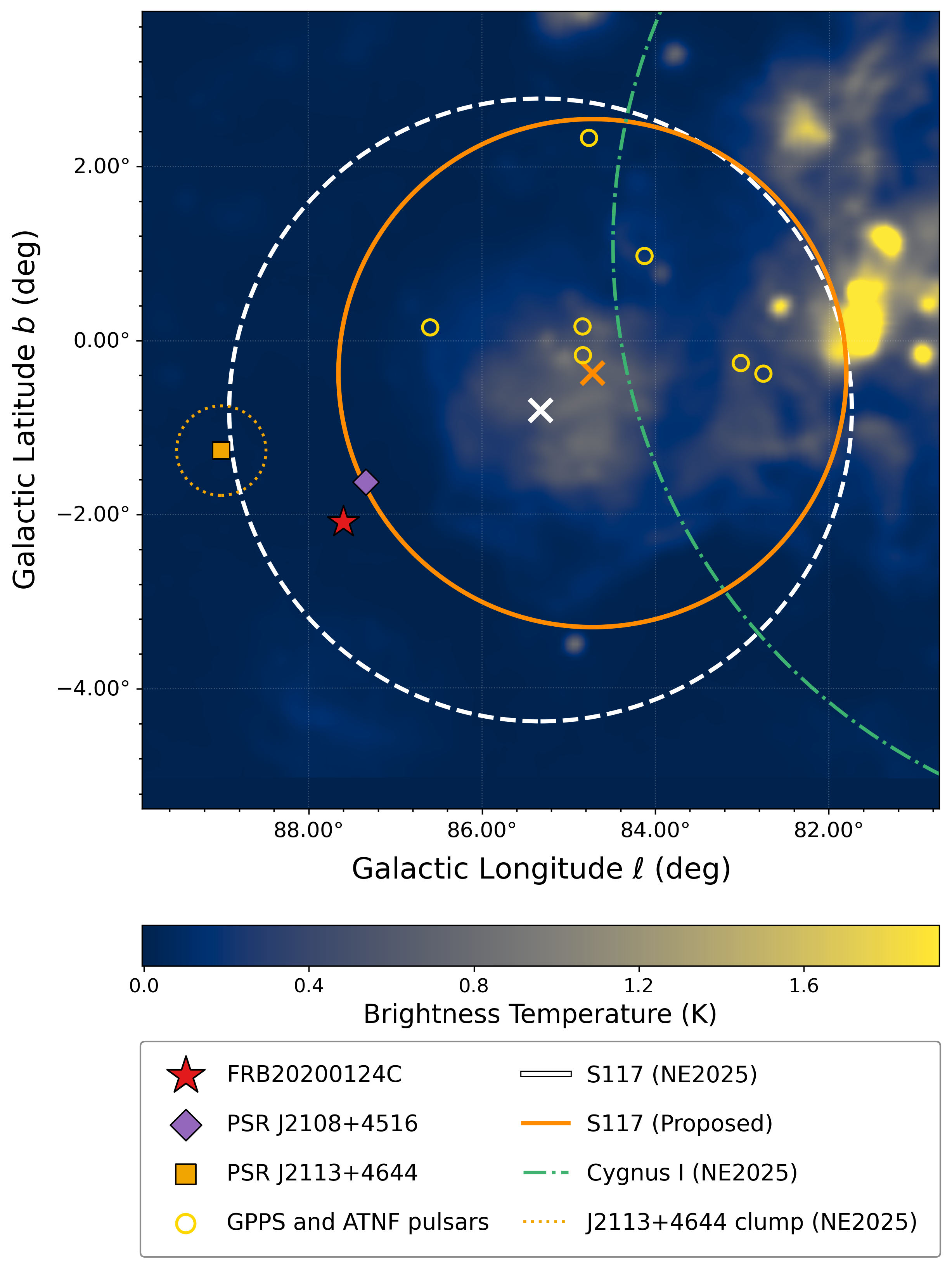}
    \caption{S117 clump comparison against a brightness temperature background inferred from the Sino-German 6\,cm Survey  \citep{Gao2019}. The published NE2025 boundary and center (white dashed circle, white cross) versus the recentered clump recommended in this work (Section~\ref{sec:analysis_s117}; orange solid circle, orange cross). FRB\,20200124C (red star), PSR\,J2108+4516 (purple diamond), the FAST-GPPS and ATNF pulsars used in the joint fit (yellow circles), and PSR\,J2113+4644 (orange square, with its own separate NE2025 clump, dotted) as well as the NE2025 Cygnus~I clump boundary (green dash-dot line) are shown for reference.}
    \label{fig:s117_refit}
\end{figure}

The recommended clump is recentered to $\ell=84.726^\circ$, $b=-0.375^\circ$, at a distance $D_c=1.7$\,kpc, with radius $r_c=0.0869$\,kpc, electron density $n_e=1.409$\,cm$^{-3}$, and fluctuation parameter $F_c=10.3$ (Figure~\ref{fig:s117_refit}). Under the revised clump, PSR\,J2108+4516's DM prediction ($82.17$\,pc\,cm$^{-3}$) is consistent with its average observed DM ($83.5$\,pc\,cm$^{-3}$; \citealp{Andersen2023}). Its scattering prediction falls from $36.7$\,ms to $4.14$\,ms, bringing the measured $0.27$\,ms to within NE2025's $1$--$2\sigma$ scatter. The predicted Galactic disk contribution to the DM of FRB\,20200124C under our revision is $314.6$\,pc\,cm$^{-3}$, below its $\mathrm{DM}_\mathrm{obs}=381.7$\,pc\,cm$^{-3}$, and its $\tau_\mathrm{NE2025}$ at 1\,GHz is $1.10$\,ms (down from $59.9$\,ms), also below its $\tau_\mathrm{obs}=2.03$\,ms, as expected for an extragalactic source.

\section{Discussion} \label{sec:discussion}
FRBs at near model-maximum DM sightlines can flip Galactic/extragalactic classification depending on which model sets the cutoff (Section~\ref{sec:FRB20200124C}). Galactic electron density models are most uncertain near the plane, and their predictions at $|b|<10^\circ$ warrant more caution than those at high latitude. FRB\,20220319D showed that NE2001 and YMW16 predictions can exceed an extragalactic burst's DM at low latitude \citep{Ravi2025}; FRB\,20200124C ($b=-2.1^\circ$) is a further example with NE2025, and shows that precise localization also matters where density gradients are large. FRB detection pipelines should therefore avoid discarding a source on a single model's cutoff. Disagreement between models identifies sightlines that warrant closer inspection, though it does not measure model uncertainty, which can only be assessed against observations. Detectors already use YMW16 and NE2001 \citep{Amiri2018}. NE2025 supersedes NE2001 \citep{Ocker2026} and is the preferred choice where a single estimate is needed. For the task of retaining candidate FRBs, keeping the NE2001 and YMW16 predictions alongside NE2025 is recommended. As a step in this direction, we present \texttt{mwdmlut}\footnote{\url{https://github.com/amozdan/mwdmlut}}, a publicly available all-sky lookup table classifying a sightline's DM as Galactic, ambiguous, or extragalactic by comparing simultaneously against NE2001, NE2025, and YMW16's maximum Galactic DM. The table reports each model's maximum DM as published and applies no uncertainty margin. Detection of ambiguously extragalactic sources, where Galactic classification differs between models, will be the most informative for future model revisions.

Unlike NE2001, NE2025 is not explicitly calibrated against recent AGN angular-broadening measurements. VLBI surveys of AGN \citep{Pushkarev2015, Koryukova2022} offer a possible independent check, although a comparison with model predictions depends on separating interstellar broadening from intrinsic source structure. A future iteration of NE2025 could fit the disk ISM and Galactic halo electron-density structure jointly, leveraging the growing samples of FRBs, AGN scattering measurements, and pulsar observations. Scintillation measurements could likewise contribute to ISM mapping and model comparison. Southern instruments covering the Galactic center direction would fill the largest gap in our sample's sky coverage. The refit combining both FRBs and pulsars, demonstrated here for the Perseus arm and S117 clump, alongside the joint AGN/pulsar/FRB approach proposed above, is a template for the same approach applied globally.

We note the limitations of our methodology. The sample is restricted to sightlines where NE2025 predicts scattering above $\tau_\mathrm{floor}$; directions where the model predicts scattering below this threshold were excluded regardless of their observed scattering. Similarly, high-scattering FRBs are selected against detection by CHIME/FRB \citep{McGregor2026}, and gaps in FRB detection due to ISM scattering have been shown to occur \citep{Patil2026}. Therefore, our sample does not represent a complete census of low-latitude sightlines or other highly scattering regions of the ISM. Within the sample, the analysis identifies model over-prediction only: sightlines where $\tau_\mathrm{obs} < \tau_\mathrm{NE2025}$. Under-prediction is accessible, in principle, through all-sky pulsar surveys that discover Galactic radio pulsars with high scattering, where $\tau_\mathrm{obs} > \tau_\mathrm{NE2025}$, such as the CHIME All-sky Multiday Pulsar Stacking Search \citep{Andrade2025}. However, the CHIME field of view limits the sample to declinations $>-9.5^\circ$, placing the Galactic center outside the accessible footprint. In this respect, the Square Kilometre Array (SKA) \citep{Dewdney2009} will complement CHIME's Northern-Hemisphere coverage. SKA-LOW ($50$--$350$\,MHz) is itself vulnerable to scattering FRBs beyond detection at its frequencies, but its improved sensitivity would extend our floor-limited methodology to higher Galactic latitudes, with smaller Galactic scattering values. Conversely, above $\sim\!5$\,GHz (SKA-MID Bands 5a/5b), scattering becomes a negligible effect on detectability, potentially revealing FRB populations in dense plasma environments invisible to CHIME or SKA-LOW alike \citep{Curtin2026}.

\section{Conclusions}\label{sec:conclusions}

We have presented the first population-scale test of a Galactic electron density model (NE2025) using FRBs, which probe the ionized ISM independently of the pulsar population used to calibrate the model. Drawing on \nsample\ localized sightlines from the Second CHIME/FRB Baseband Catalog \citep{CHIME2026basecat2}, we compared measured scattering timescales against NE2025 predictions \citep{Ocker2026} along low-latitude directions where $\tau_\mathrm{NE2025}$ was in principle measurable by our instrument. For CHIME/FRB, this test depends on baseband data: coherent de-dispersion provides the time resolution, and interferometry the localization. 

For the bulk of our sample, NE2025 scattering predictions agree with observations within the adopted empirical scatter. The discrepant tail concentrates along a region within the Perseus arm. A regional revision to the arm's fluctuation parameter, informed jointly by the Perseus arm pulsars and the FRBs in our sample, substantially reduces the excess while leaving the arm's density, and its DM fit to the pulsars across the full arm crossing, unchanged (Section~\ref{sec:analysis_perseus}).

FRB\,20200124C illustrates the complementary information available from a single well-characterized sightline. Its refined baseband localization places it behind the S117 H\,\textsc{ii} region clump of the Cygnus complex, and the parallax-anchored PSR\,J2108+4516 \citep{Andersen2023} independently constrains the same electron column. A joint refit of the clump, incorporating both sources alongside the FAST-GPPS pulsars that originally motivated it, finds the correction to be predominantly geometric: S117 is farther and slightly more compact than published (Section~\ref{sec:analysis_s117}).

Taken together, these results identify the Perseus arm and S117 clump as two regions where FRBs directly constrain Galactic model components, and we provide revised parameters for both. They also point to a practical recommendation for surveys adopting NE2025: query more than one Galactic model when classifying sources with DM near the Galactic maximum, rather than relying on a single model's cutoff, and we present \texttt{mwdmlut} as a public tool for doing so. As FRB catalogs continue to grow, population-level tests like this one offer an increasingly powerful, pulsar-independent check on Galactic electron density models.

\section{Acknowledgements}
We acknowledge that CHIME is located on the traditional, ancestral, and unceded territory of the Syilx/Okanagan people. We are grateful to the staff of the Dominion Radio Astrophysical Observatory, which is operated by the National Research Council of Canada. CHIME operations are funded by a grant from the NSERC Alliance Program and by support from McGill University, University of British Columbia, and University of Toronto. CHIME was funded by a grant from the Canada Foundation for Innovation (CFI) 2012 Leading Edge Fund (Project 31170) and by contributions from the provinces of British Columbia, Québec and Ontario. The CHIME/FRB Project was funded by a grant from the CFI 2015 Innovation Fund (Project 33213) and by contributions from the provinces of British Columbia and Québec, and by the Dunlap Institute for Astronomy and Astrophysics at the University of Toronto. Additional support was provided by the Canadian Institute for Advanced Research (CIFAR), the Trottier Space Institute at McGill University, and the University of British Columbia. The CHIME/FRB baseband recording system is funded in part by a CFI John R. Evans Leaders Fund award to IHS.
The authors acknowledge the use of the Canadian Advanced Network for Astronomy Research (CANFAR) Science Platform operated by the Canadian Astronomy Data Centre (CADC) and the Digital Research Alliance of Canada, with support from the National Research Council of Canada (NRC), the Canadian Space Agency (CSA), CANARIE, and the Canadian Foundation for Innovation (CFI). 

We thank Bridget Andersen for assistance with the PATH result.

A.P.C. is a Canadian SKA Scientist and is funded by the Government of Canada / est financ\'ee par le gouvernement du Canada. F.A.D. is a Canadian SKA Scientist and is funded by the Government of Canada / est financ\'e par le gouvernement du Canada. F.A.D. also acknowledges prior support by the National Radio Astronomy Observatory with the Jansky Postdoctoral Fellowship. E.F. is supported by the National Science Foundation under grant AST-2407399. V.M.K. holds the Lorne Trottier Chair in Astrophysics \& Cosmology, a Distinguished James McGill Professorship, and receives support from an NSERC Discovery grant (RGPIN 228738-13). N.M. acknowledges the support of a Fonds de recherche du Qu\'ebec grant (2002487). A.P. is a Trottier Space Institute Postdoctoral Fellow. A.B.P.~acknowledges support by NASA through the NASA Hubble Fellowship grant \mbox{HST-HF2-51584.001-A} awarded by the Space Telescope Science Institute, which is operated by the Association of Universities for Research in Astronomy, Inc., under NASA contract \mbox{NAS5-26555}. A.B.P.~also acknowledges prior support from a Banting Fellowship, a McGill Space Institute~(MSI) Fellowship, and a Fonds de Recherche du \mbox{Qu\'ebec -- Nature} et Technologies~(FRQNT) Postdoctoral Fellowship. S.P.E.T. is a Fonds de Recherche du Qu\'ebec -- Nature et Technologies (FRQNT) doctoral fellow (2007570). M.W.S. acknowledges support from the French government under the France 2030 investment plan, as part of the Initiative d'Excellence d'Aix-Marseille Universit\'e -- A*MIDEX (AMX-23-CEI-088). C.L. acknowledges support from the Miller Institute for Basic Research at UC Berkeley. K.T.M. is a Wolfe Fellow in Scientific and Technological Literacy. D.M. acknowledges support from the French government under the France 2030 investment plan, as part of the Initiative d'Excellence d'Aix-Marseille Universit\'e -- A*MIDEX (AMX-23-CEI-088). M.N. is a Fonds de Recherche du Qu\'ebec -- Nature et Technologies (FRQNT) postdoctoral fellow. K.N.~acknowledges support by NASA through the NASA Hubble Fellowship grant \mbox{HST-HF2-51582.001-A} awarded by the Space Telescope Science Institute, which is operated by the Association of Universities for Research in Astronomy, Inc., under NASA contract \mbox{NAS5-26555}. S.S.P. is supported by the National Science Foundation under Grant AST-2407399. P.S. acknowledges the support of an NSERC Discovery Grant (RGPIN-2024-06266). FRB and pulsar research at UBC is supported by an NSERC Discovery Grant and by the Canadian Institute for Advanced Research. The AstroFlash research group at McGill University, University of Amsterdam, ASTRON, and JIVE is supported by: a Canada Excellence Research Chair in Transient Astrophysics (CERC-2022-00009); an Advanced Grant from the European Research Council (ERC) under the European Union's Horizon 2020 research and innovation programme (`EuroFlash'; Grant agreement No.~101098079); an NWO-Vici grant (`AstroFlash'; VI.C.192.045); an NSERC Discovery Grant (RGPIN-2025-06681); an ERC Starting Grant (`EnviroFlash'; Grant agreement No.~101223057); and an NWO-Veni grant (VI.Veni.222.295).

\appendix

\section{FRB Sightlines with Scattering Below the NE2025 Prediction}\label{app:table}

Table~\ref{tab:underscattered} lists the \nundersc\ FRBs from the Second CHIME/FRB Baseband Catalog \citep{CHIME2026basecat2} with scattering below the prediction of the NE2025 Galactic electron density model, as  described in Section~\ref{sec:underscatter}.  $\tau_{\rm obs}$ is the scattering timescale at 1\,GHz, measured via the \texttt{fitburst} procedure described in Section~\ref{sec:fitburst}; the uncertainty in parentheses is the fit's outputted uncertainty, in units of the least significant digit shown, floored at $0.32\,\mu\mathrm{s}$ at 1\,GHz to avoid displaying an unrealistically small error. $\tau_{\rm NE2025}$ is the maximum Milky Way disk contribution as predicted by NE2025, for extragalactic plane-wave geometry \citep{Ocker2026}.

For FRBs where the no-scattering fit was preferred, the fitted burst width is used as a conservative upper limit on the scattering timescale, under the assumption that the observed burst width is entirely due to scattering. These FRBs have their $\tau_{\rm obs}$ flagged with $^{\dagger}$.

\begin{longtable}{l r r c c}
\caption{FRBs with $\tau_{\rm obs}<\tau_{\rm NE2025}$ ($N = 114$)}\label{tab:underscattered}\\

\hline\hline
TNS name & $l$ & $b$ & $\tau_{\rm obs}$ & $\tau_{\rm NE2025}$ \\
 & ($^\circ$) & ($^\circ$) & (ms) & (ms) \\
\hline
\endfirsthead

\multicolumn{5}{c}{\tablename\ \thetable{} \textit{(continued)}} \\[0.5ex]
\hline\hline
TNS name & $l$ & $b$ & $\tau_{\rm obs}$ & $\tau_{\rm NE2025}$ \\
 & ($^\circ$) & ($^\circ$) & (ms) & (ms) \\
\hline
\endhead

\hline
\endfoot

\hline\hline
\endlastfoot

FRB20190106B & 99.2 & -10.2 & 0.0060(3) & 0.00850 \\
FRB20190110A & 156.4 & -0.7 & 0.0140(7) & 0.463 \\
FRB20190210B & 192.0 & 11.6 & 0.0201(7) & 0.0261 \\
FRB20190213D & 102.9 & -4.7 & 0.07(2) & 0.300 \\
FRB20190517C & 183.4 & 1.1 & 0.027(1) & 0.462 \\
FRB20190613B & 159.0 & -4.9 & 0.0074(3) & 0.257 \\
FRB20190622B & 153.1 & 9.9 & 0.011(1) & 0.0580 \\
FRB20190714D & 60.8 & -1.6 & 0.06(1)$^{\dagger}$ & 1.20 \\
FRB20190720B & 112.5 & 2.0 & 0.16(1) & 0.778 \\
FRB20190728A & 161.0 & -7.2 & 0.0013(3)$^{\dagger}$ & 0.141 \\
FRB20191014B & 198.9 & -9.2 & 0.026(3) & 0.0600 \\
FRB20191212F & 154.5 & 4.5 & 0.127(5) & 0.284 \\
FRB20191213D & 183.7 & 3.5 & 0.076(8) & 0.230 \\
FRB20191217D & 162.7 & 1.8 & 0.0067(7)$^{\dagger}$ & 0.418 \\
FRB20191221D & 158.6 & -5.8 & 0.114(2) & 0.210 \\
FRB20191226D & 196.5 & 8.0 & 0.040(2) & 0.0960 \\
FRB20191229B & 116.2 & 7.6 & 0.019(1) & 0.0715 \\
FRB20200104C & 145.2 & 2.2 & 0.028(1) & 0.433 \\
FRB20200112E & 155.1 & -1.7 & 0.055(5) & 0.437 \\
FRB20200115D & 178.9 & 2.2 & 0.0097(5)$^{\dagger}$ & 0.409 \\
FRB20200124C & 87.6 & -2.1 & 2.0(3) & 59.9 \\
FRB20200128B & 157.7 & -9.0 & 0.0135(5) & 0.0790 \\
FRB20200210B & 142.9 & 1.4 & 0.095(7) & 0.152 \\
FRB20200722D & 37.7 & 4.3 & 0.212(7) & 0.816 \\
FRB20200917B & 106.9 & 3.2 & 0.44(2) & 0.596 \\
FRB20200921B & 198.7 & 9.3 & 0.0337(9) & 0.0562 \\
FRB20201017F & 100.5 & 0.7 & 0.15(2) & 1.26 \\
FRB20201022C & 115.4 & -7.5 & 0.044(3) & 0.0956 \\
FRB20201105D & 151.2 & 5.8 & 0.113(2) & 0.212 \\
FRB20201113B & 98.0 & -8.7 & 0.0165(7) & 0.0187 \\
FRB20201222A & 113.5 & -4.0 & 0.010(2) & 0.415 \\
FRB20210105E & 191.3 & -2.4 & 0.049(5) & 0.292 \\
FRB20210105F & 179.7 & 1.4 & 0.35(4) & 0.445 \\
FRB20210110B & 167.6 & -5.5 & 0.20(2) & 0.224 \\
FRB20210114C & 127.0 & -15.1 & 0.0023(3) & 0.00436 \\
FRB20210123D & 146.8 & 10.9 & 0.022(2) & 0.0390 \\
FRB20210125D & 139.8 & -8.3 & 0.034(2) & 0.0959 \\
FRB20210127D & 163.7 & -6.2 & 0.0047(3)$^{\dagger}$ & 0.185 \\
FRB20210206A & 146.4 & -2.5 & 0.068(2) & 0.387 \\
FRB20210216D & 178.2 & -0.6 & 0.0361(3) & 0.461 \\
FRB20210216F & 130.1 & 3.2 & 0.0419(3)$^{\dagger}$ & 0.0597 \\
FRB20210303H & 171.0 & 2.5 & 0.28(2) & 0.388 \\
FRB20210304E & 192.1 & -3.7 & 0.0232(5) & 0.348 \\
FRB20210409C & 195.3 & 9.4 & 0.0093(3) & 0.0570 \\
FRB20210430A & 170.1 & 8.3 & 0.009(1) & 0.0993 \\
FRB20210504B & 111.0 & -7.0 & 0.0104(6) & 0.106 \\
FRB20210506A & 167.3 & 10.1 & 0.038(3)$^{\dagger}$ & 0.0564 \\
FRB20210521B & 145.0 & 4.2 & 0.16(3) & 0.319 \\
FRB20210524A & 55.6 & 1.7 & 0.004(23) & 1.02 \\
FRB20210531E & 153.9 & -0.7 & 0.020(9) & 0.333 \\
FRB20210603D & 115.9 & 0.6 & 0.075(3) & 0.406 \\
FRB20210614B & 141.5 & -7.3 & 0.029(2) & 0.134 \\
FRB20210623A & 103.1 & -7.5 & 0.038(2) & 0.0590 \\
FRB20210714A & 148.2 & 5.9 & 0.026(1) & 0.205 \\
FRB20210720E & 147.9 & -5.5 & 0.080(4) & 0.232 \\
FRB20210725A & 131.7 & 2.9 & 0.023(5) & 0.0512 \\
FRB20210726A & 157.3 & 10.5 & 0.042(4) & 0.0482 \\
FRB20210813A & 162.1 & -5.7 & 0.0156(3)$^{\dagger}$ & 0.212 \\
FRB20210816A & 168.2 & -6.3 & 0.042(3)$^{\dagger}$ & 0.181 \\
FRB20210817B & 90.1 & 3.5 & 0.11(1) & 0.470 \\
FRB20210822C & 102.0 & -6.4 & 0.0434(3) & 0.112 \\
FRB20210906A & 56.7 & 0.6 & 0.17(2) & 3.44 \\
FRB20210914A & 164.8 & 6.4 & 0.0038(3) & 0.176 \\
FRB20210925A & 154.4 & 10.1 & 0.0091(3) & 0.0546 \\
FRB20211001B & 144.6 & -0.3 & 0.0098(3) & 0.364 \\
FRB20211003E & 170.1 & -9.8 & 0.033(2) & 0.0608 \\
FRB20211008E & 102.5 & -6.8 & 0.0045(3) & 0.0884 \\
FRB20211009A & 159.3 & -2.0 & 0.027(2) & 0.416 \\
FRB20211013A & 161.4 & -4.7 & 0.098(6) & 0.271 \\
FRB20211204B & 218.0 & 3.2 & 0.05(2) & 0.466 \\
FRB20211210B & 113.2 & 11.3 & 0.0013(3) & 0.0124 \\
FRB20211220B & 145.0 & -7.1 & 0.0144(6) & 0.145 \\
FRB20220209B & 124.1 & 7.3 & 0.0084(7) & 0.0393 \\
FRB20220213B & 148.6 & 3.1 & 0.028(2) & 0.382 \\
FRB20220218A & 121.7 & 5.3 & 0.0084(3) & 0.122 \\
FRB20220228E & 170.5 & 4.0 & 0.007(2) & 0.310 \\
FRB20220301D & 168.0 & 9.4 & 0.0077(3) & 0.0709 \\
FRB20220306B & 151.2 & 0.9 & 0.0020(3)$^{\dagger}$ & 0.426 \\
FRB20220312C & 163.4 & 7.4 & 0.028(2) & 0.134 \\
FRB20220313E & 155.0 & -0.1 & 0.32(2) & 0.473 \\
FRB20220315E & 155.7 & -6.3 & 0.041(2) & 0.183 \\
FRB20220331B & 150.3 & 8.5 & 0.074(8) & 0.0922 \\
FRB20220401A & 69.5 & -2.3 & 0.032(2) & 0.693 \\
FRB20220416A & 90.1 & -2.2 & 0.0528(9) & 1.05 \\
FRB20220421A & 129.7 & 8.8 & 0.006(2) & 0.0113 \\
FRB20220423C & 215.6 & 9.5 & 0.020(1) & 0.0311 \\
FRB20220503A & 161.7 & -2.1 & 0.016(1) & 0.271 \\
FRB20220509A & 129.6 & -10.7 & 0.014(3) & 0.0242 \\
FRB20220622A & 116.3 & -4.2 & 0.125(8) & 0.346 \\
FRB20220707B & 124.7 & 10.0 & 0.0097(8) & 0.0122 \\
FRB20220709A & 165.4 & 4.9 & 0.040(2) & 0.253 \\
FRB20220715B & 138.9 & -11.3 & 0.0079(5) & 0.0297 \\
FRB20220716E & 122.3 & -3.3 & 0.0142(4)$^{\dagger}$ & 0.261 \\
FRB20220802A & 172.9 & 5.9 & 0.09(1) & 0.202 \\
FRB20221025G & 121.5 & -8.9 & 0.016(1) & 0.0442 \\
FRB20221107J & 206.6 & 5.4 & 0.167(9) & 0.226 \\
FRB20221203N & 122.0 & -10.4 & 0.025(1) & 0.0281 \\
FRB20221213G & 124.8 & -10.3 & 0.0180(6)$^{\dagger}$ & 0.0252 \\
FRB20221231E & 148.8 & 12.0 & 0.0013(3) & 0.0264 \\
FRB20230110A & 116.1 & -5.0 & 0.169(6) & 0.265 \\
FRB20230122B & 126.8 & -8.9 & 0.0120(9) & 0.0314 \\
FRB20230218B & 138.3 & 4.1 & 0.022(5) & 0.0381 \\
FRB20230414B & 121.8 & -11.1 & 0.0097(3)$^{\dagger}$ & 0.0211 \\
FRB20230420B & 133.0 & 3.9 & 0.030(2) & 0.0353 \\
FRB20230426F & 101.8 & -0.4 & 0.32(1) & 1.25 \\
FRB20230429D & 97.3 & 0.5 & 0.050(2) & 1.41 \\
FRB20230512F & 144.4 & -0.2 & 0.17(1) & 0.382 \\
FRB20230605B & 118.0 & 0.4 & 0.34(2) & 0.623 \\
FRB20230706C & 154.1 & -8.3 & 0.023(8) & 0.100 \\
FRB20230709B & 146.7 & 4.1 & 0.1(2) & 0.322 \\
FRB20230712B & 62.4 & -1.9 & 0.08(1) & 0.928 \\
FRB20230720C & 116.6 & 11.4 & 0.0048(3) & 0.0116 \\
FRB20230805C & 183.9 & -10.9 & 0.0182(7) & 0.0383 \\
FRB20230905A & 84.5 & 7.8 & 0.0096(3) & 0.0102 \\
\end{longtable}

\bibliography{bib}{}
\bibliographystyle{aasjournalv7}

\end{document}